\documentclass[twocolumn,apj]{aastex631}

\usepackage{amsmath}
\usepackage{graphicx}
\usepackage{ltablex}
\usepackage{natbib}
\usepackage{hyperref}
\usepackage{verbatim}
\usepackage{float}
\usepackage{placeins}
\usepackage[normalem]{ulem}
\usepackage{comment}

\definecolor{deepgreen}{RGB}{0,100,0}

\newcommand{\luca}[1]{\textcolor{purple}{[{\bf Luca- #1}]}}

\begin{document}
% Tu información

\title{Milli-lensing and Cold Dark Matter (TNG) Subhaloes. II. Application to the "Dragon Arc" transient images

}

\shorttitle{Dragon Arc millilensing}
\author{Evencio Mediavilla}
\affiliation{Instituto de Astrofísica de Canarias, Vía Láctea S/N, La Laguna, E-38200 Tenerife, Spain}
\affiliation{Departamento de Astrofísica, Universidad de la Laguna, La Laguna, E-38200 Tenerife, Spain}
\email{emg@iac.es}
\author{Felix M. Heinze}
\affiliation{Friedrich-Schiller-Universität Jena, Theoretisch Physikalisches Institut, 07743 Jena, Germany}
\author{Giulia Despali}
\affiliation{Dipartimento di Fisica e Astronomia “Augusto Righi”, Alma Mater Studiorum Università di Bologna, Via Piero Gobetti 93/2, 40129 Bologna, Italy}
\affiliation{INAF-Osservatorio di Astrofisica e Scienza dello Spazio di Bologna, Via Piero Gobetti 93/3, 40129 Bologna, Italy}
\affiliation{INFN—Sezione di Bologna, Viale Berti Pichat 6/2, 40127 Bologna, Italy}
\author{Luca Teodori}
\affiliation{Instituto de Astrofísica de Canarias, Vía Láctea S/N, La Laguna, E-38200 Tenerife, Spain}
\affiliation{Departamento de Astrofísica, Universidad de la Laguna, La Laguna, E-38200 Tenerife, Spain}
\author{Jorge Martín Camalich}
\affiliation{Instituto de Astrofísica de Canarias, Vía Láctea S/N, La Laguna, E-38200 Tenerife, Spain}
\affiliation{Departamento de Astrofísica, Universidad de la Laguna, La Laguna, E-38200 Tenerife, Spain}

\begin{abstract}

The existence of subhaloes and their properties are crucial predictions of cosmological models. Gravitational milli-lensing can allow the detection and study of a population of subhaloes. Previous studies of the distribution of transient-image offsets relative to the critical curve in the Dragon Arc have reported inconsistencies with the hypothesis of micro- or milli-lensing by stars or Cold Dark Matter (CDM) subhaloes in the lens cluster, Abell 370. Those studies, however, are based on analytical subhalo density profiles of low lensing efficiency. We demonstrate that numerical density profiles inferred from cosmological simulations can be compact enough to produce observable effects in the Dragon Arc. Here we combine numerical IllustrisTNG subhalo mass profiles with high S/N probability distributions of magnification derived from microlensing magnification maps, to study the hypothesis of milli-lensing by subhaloes in the lens cluster. We find that CDM subhaloes spanning a range of compactness, stars in the cluster, or a mixed population of both can reproduce the overall skewness and width of the observed distribution of transient-image offsets from the critical curve. We consider mass fractions in stars and/or subhaloes, $0.001\lesssim \alpha\lesssim 0.04$, consistent with the  predictions by TNG simulations. The best fit to the offset histogram, either for subhaloes or stars, gives a mass fraction in milli- or micro-lenses of $\alpha\sim 0.02$ with confidence interval $0.007\lesssim\alpha\lesssim0.038$ at 90\% C.L. in the case of the subhaloes (in the case of stars, only a lower level $\alpha\gtrsim 0.008$ at 90\% C.L. is determined).  
\end{abstract}


\section{Introduction}

When a background galaxy is aligned with a foreground galaxy cluster, gravitational lensing can give rise to giant luminous arcs (\citealp{1987A&A...172L..14S,1988A&A...191L..19S,1989ApJ...336....1L}) that arise close to the critical curve of the lens — a closed curve along which the magnification formally diverges. This extreme magnification has two profound observational consequences. First, it allows the observation of individual stellar sources in the background galaxy, which would otherwise remain undetected at cosmological distances (\citealp{miralda1991,dai2018,kelly2018,chen2019,welch2022,fudamoto2024,diego2024review,2025ApJ...978L...5B}). Second, near the critical curve, the lens mapping stretches a small region of the source plane across a much larger region of the image plane, greatly enhancing the effective number of potential compact mass perturbers — such as intracluster stars and dark matter subhaloes — per unit area of the source plane. This significantly increases the probability that a lensed stellar image is perturbed by one of these objects, making giant arcs uniquely powerful laboratories for detecting  substructure in galaxy clusters, even when its intrinsic abundance is low.

One particularly favorable system for this type of study is the Dragon Arc, the gravitationally lensed image of a spiral galaxy
at $z=0.7251$ produced by the foreground cluster Abell 370 at $z = 0.375$. JWST and HST observations have revealed microlensed stellar transients fainter than $m_\mathrm{AB} > 26.5$ closely following the winding critical curve of A370 along all sections of the arc \citep{2025NatAs...9..428F,2026arXiv260422702P}. \cite{2025ApJ...978L...5B} find that these stellar images are not distributed symmetrically around the critical curve; instead, they cluster in a band of roughly 4.5 kpc width, shifted by about 700 pc toward the inner edge of the curve, producing a negatively skewed offset distribution with a 24:9 ratio of detections on the inner versus outer side. This asymmetry constitutes an observational signature that can be used to constrain the properties of the micro- and/or milli-lens populations. Trying to fit the observed distribution of transient image offsets from the critical curve, \cite{2025ApJ...978L...5B} modeled the observed distribution of transient-image offsets from the critical curve. They found that, although intracluster stars alone produce some skewness due to differences in the caustic structure between the two image parities, the predicted mean offset ($\sim -0.04$ kpc) and width ($\sim 1.4$ kpc) are substantially smaller than the observed values. Obviously, the lack of smoothness of the critical curve, the varying steepness of the magnification profile across it, and its irregular intersections with the lensed galaxy, together with the Poisson noise from the limited number of transient images, make a detailed one-to-one match between model and measurements unrealistic. Nevertheless, the model should at least reproduce the global off-centering and width of the observed offset histogram. The key requirement is therefore that the model can produce transient images at relatively large distances from the critical curve, which controls the width and extended tail of the observed histogram. \cite{2025ApJ...978L...5B} find that adding  Cold Dark Matter (CDM) subhalos in the mass range $10^{6-8}\,M_\odot$ broadens the band but shifts detections preferentially toward the outer edge of the critical curve — the opposite of what is observed. Importantly, these conclusions are based on analytical  Navarro–Frenk–White \citep[NFW]{1996ApJ...462..563N,1997ApJ...490..493N} mass profiles, which represent a specific choice of subhalo density profile.
However, recent results from cosmological simulations (see, e.g., \citealp{2024MNRAS.52711996H}) show that the numerical mass density profiles of subhaloes span a variety of shapes depending on their intrinsic properties, evolutionary history, and location within the host halo — shapes that cannot be reproduced by analytical NFW profiles, which tend to have low lensing efficiency due to their limited concentration and shallow inner log-slope.

On the other hand, a technical challenge in dealing with the asymmetry in the distribution of transient-image offsets with respect to the critical curve arise from the calculation of the micro- or milli-lensing magnification statistics. The transient-image offset distribution depends on 
%the ratios between 
the transient-image magnification probabilities calculated at different distances from the critical curve. To account for the detection of individual stars, these probabilities must be evaluated at very high magnifications, i.e., at very low probabilities. Consequently, methods based on sampling the magnifications of a random distribution of source positions — where events with magnification exceeding 1000 are rare — may be affected by noise, and may fail in accurately estimating the tail of the Probability Density Function (PDF) of the magnifications. Instead, we base our determination of the magnification statistics on the direct application of the numerical inverse ray-shooting (\citealp{kayser1986,schneider1987,wambsganss1992,wambsganss1999}) and inverse polygon mapping techniques (\citealp{mediavilla2006,mediavilla2011,jimenezvicente2022}) at different distances from the critical curve, weighted by the global macro-magnification induced by the cluster, to generate high S/N PDFs. 

The main goal of this work is, then, to combine subhalo density profiles from the IllustrisTNG simulation with high-S/N microlensing magnification PDFs, in order to test whether the main features of the observed distribution of transient-image offsets from the critical curve in the Dragon Arc can be reproduced within a CDM framework. 

The paper is organized as follows. In section 2 TNG data are presented and analyzed. Section 3 is devoted to the methodology used to model the observations. The modeling results are described in section 4. In section  5, the suitability of a mixed population of stars and subhaloes is discussed, as well as some implications about variability inferred from magnification maps. Finally, the main results are summarized in section 6.

\section{TNG simulations data}

We use data from IllustrisTNG, a suite of cosmological magnetohydrodynamical simulations performed with the moving-mesh code \textsc{Arepo}. The simulations follow dark matter, gas, stars and supermassive black holes, including radiative cooling, star formation, stellar evolution, and stellar and black-hole feedback \citep{Nelson2019TNGData, Weinberger2017, Pillepich2018Model}. The complementary TNG50, TNG100 and TNG300 volumes provide different balances between spatial and mass resolution and the number of massive host systems. Haloes are identified using a friends-of-friends (FoF) algorithm, and gravitationally bound substructures are identified using \textsc{Subfind}.

For the projected mass fractions presented in Section \ref{sec:mass_fractions}, we use TNG300-1 at redshift $z=0$\footnote{The  distributions of the compactness proxy of the subhaloes, $V_{\rm max}$,  at $z=0.380$ and $z=0$ are very similar. We adopt the $z=0$ data, which provide better statistics.} (snapshot 99). This simulation has a comoving box side length of approximately $302.6\,\mathrm{Mpc}$, a dark-matter particle mass of approximately $5.9\times10^7\,\mathrm{M}_{\odot}$, and a target baryonic mass resolution of approximately $1.1\times10^7\,\mathrm{M}_{\odot}$. We select hosts with $10^{14}\leq M_{200}/\mathrm{M}_{\odot}\leq4\times10^{15}$, where $M_{200}$ is the mass within a sphere whose mean density is 200 times the critical density. This selection yields 280 hosts, with actual masses extending up to $1.54\times10^{15}\,\mathrm{M}_{\odot}$. Their particle data and group catalogues provide the positions, masses, and subhalo membership used to construct the projected mass fractions.

\subsection{Fraction of mass in stars and subhaloes}
\label{sec:mass_fractions}

For each host, we define an approximate Einstein-radius scale normalized to Abell 370, 
\begin{equation}
     R_0=200\,\mathrm{kpc} \left(\frac{M_{200}}{3\times10^{15}\,\mathrm{M}_{\odot}}\right)^{1/2}
\end{equation}
and consider the projected annulus $0.9R_0\leq R\leq1.1R_0$. The radius normalization of $200\,\mathrm{kpc}$ corresponds approximately to the effective Einstein radius of Abell 370: \cite{Richard2010A370} report $39\pm2$ arcsec for a source at redshift $z_{\mathrm{s}}=2$. We adopt $3\times10^{15}\,\mathrm{M}_{\odot}$ as the cluster mass associated with this normalization \citep{Umetsu2011A370} and scale the radius with $M_{200}^{1/2}$. This prescription provides an Abell 370 normalized proxy for the Einstein radius. The actual Einstein radius also depends on the projected mass distribution and lens--source geometry, and is not calculated separately for each simulated host and each line of sight. In the selected sample, $R_0$ ranges from $36.6$ to $143.1\,\mathrm{kpc}$.

For computing the projected mass fractions an annulus is centered on the minimum-potential position of the host. After accounting for the periodic simulation boundaries, we project the host's FoF-member particles along 100 isotropically sampled viewing directions. For each host and viewing direction, we add up the mass of the host's particles that project into the annulus. This total includes gas, dark matter, stars, stellar winds, and black holes. We then measure the mass contributed by each component of interest and divide it by the total mass in the same annulus to obtain its mass fraction. For the subhalo mass fraction, we include satellites identified as genuine subhaloes by the simulation catalogue (\texttt{SubhaloFlag}=1), excluding the central subhalo. We impose no additional minimum satellite mass or number of dark-matter particles. Each satellite contributes only the mass of its particles that project into the annulus. 

Stellar particles are selected from particle type 4, requiring positive \texttt{GFM\_StellarFormationTime}. We use their current particle masses, rather than their initial masses. The total stellar mass fraction includes all stars within the host FoF group that project into the annulus, including those in the central galaxy and satellite subhaloes, as well as stars unassigned to any subhalo. We note that the stellar and subhalo fractions describe overlapping components: stars in the selected satellites contribute to both.

\begin{figure}[h]
\centering
\includegraphics[width=0.4\textwidth]{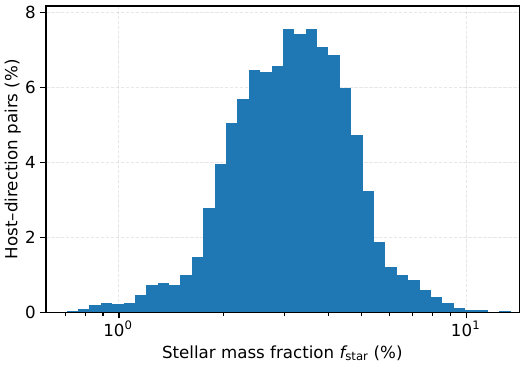}
\caption{Distribution of the projected stellar mass fraction across 28,000 host--direction pairs from 280 TNG300-1 haloes.}
\label{fig:TNG300stars}
\end{figure}

\begin{figure}[h]
\centering
\includegraphics[width=0.4\textwidth]{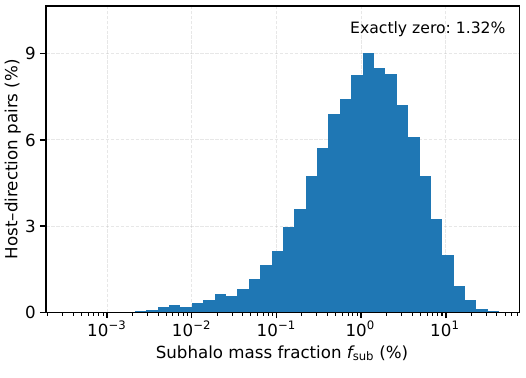}
\caption{Distribution of the projected mass fraction in selected subhaloes across 28,000 host--direction pairs from 280 TNG300-1 haloes.}
\label{fig:TNG300subhaloes}
\end{figure}

Figures~\ref{fig:TNG300stars} and \ref{fig:TNG300subhaloes} show the distributions of the total stellar and subhalo mass fractions, respectively, across all 28,000 host--direction pairs (each viewing direction contributes one measurement). The distributions therefore include both differences between hosts and variation with viewing direction. The stellar mass fraction (Figure~\ref{fig:TNG300stars}) has a median of $3.17\%$, with 16th and 84th percentiles of $2.13\%$ and $4.56\%$. Stellar mass is present in the annulus for every host--direction pair.

The subhalo mass fraction (Figure~\ref{fig:TNG300subhaloes}) has a median of $1.06\%$ and 16th and 84th percentiles of $0.217\%$ and $3.86\%$. Its distribution spans a broad range and has a tail towards high fractions. The mean of $2.11\%$ is correspondingly larger than the median. This spread reflects differences in the amount of satellites projected into the annulus across hosts and viewing directions. For 369 pairs ($1.32\%$), no mass from the selected satellites projects into the annulus. In the logarithmic histograms, positive-bin counts are normalized by the full number of host--direction pairs, and the zero fraction is reported separately.

{
\subsection{Distribution of subhaloes according to mass and maximum circular velocity,  $p(M_{sh},V_{max})$. Compactness. \label{sec:N_Q}}

\begin{figure}[h!]
\centering
\includegraphics[width=0.4\textwidth]{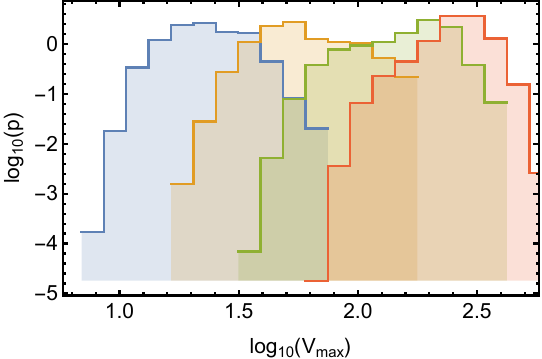}
\caption{Normalized probability, $p(\log_{10} (V_{max}))$, of finding a subhalo with maximum velocity, $V_{max}$, for several mass ranges: $10^8-10^9M_\odot$ (blue), $10^9-10^{10}M_\odot$ (orange), $10^{10}-10^{11}M_\odot$ (green) and $10^{11}-10^{12}M_\odot$ (red).}
\label{fig:PDF_LOG10V}
\end{figure}

\begin{figure}[h!]
\centering
\includegraphics[width=0.4\textwidth]{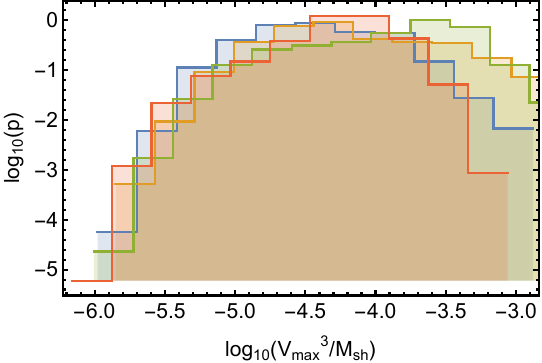}
\caption{Normalized probability, $p$, of finding a subhalo with compactness $q=(V_{max}^3/M_{sh})$. Mass ranges coded as in Figure \ref{fig:PDF_LOG10V}.}
\label{fig:PDF_LOG10Q}
\end{figure}

One of the key results of \cite{2025ApJ...984..145M} is that the lensing efficiency of TNG50 subhaloes is related to their compactness. In this section, we are going to classify the TNG300 numerical density profiles taking the maximum circular velocity, $V_{max}$, as a proxy for compactness. In Figure \ref{fig:PDF_LOG10V} we present the distribution of subhaloes with respect to $V_{max}$, for $M_{sh}$ in the mass ranges: $10^8-10^9M_\odot$, $10^9-10^{10}M_\odot$, $10^{10}-10^{11}M_\odot$ and $10^{11}-10^{12}M_\odot$.  We can see in this Figure that more massive subhaloes have larger $V_{max}$ and it is interesting to know whether this trend is in agreement with the expected scaling relationships between the subaloes mass, $M_{sh}$, and $V_{max}$ reported by \cite{2024MNRAS.52711996H} (see also \citealp{2008MNRAS.391.1685S}). According to the definition of the concentration degree, $C_v=\langle \rho (<R_{max})\rangle/\rho_c$, where $\rho_c$ is the cosmological critical density and $\langle \rho (<R_{max})\rangle$ is the mean density in the region inner to the radius where $V_{max}$ is reached,  we can write, $C_v=2 (V_{max}/H R_{max})^2$,  which implies that\footnote{At the same redshift.} if $C_v'=C_v$ then $V_{max}'^3/M'_{max}=V_{max}^3/M_{max}$, or, $V_{max}'=V_{max}(M'_{max}/M_{max})^{1/3}$. Interestingly, Heinze et al. (2024) from the TNG50 simulation determine an exponent of $0.343\pm0.007$ very close to the analytical 1/3. In Figure \ref{fig:PDF_LOG10Q}, we can see that applying a transformation $q=V_{max}^3/M_{sh}$, the distributions $p(\log_{10}(q))$ for different values of $M_{sh}$ match very well. This is a striking self-similarity  that indicates that the distribution of the compactness proxy, $q$, is approximately independent of subhalo mass over the mass range considered.

}

\subsection{TNG simulations softening length and impact of the inner slope of the mass density profile. \label{sec:softening}}

A subhalo aligned with an image generated by the cluster can split this image in several subimages. The separation between the subimages depends on the enclosed mass, which in turn is a combination of the macro-magnification induced by the cluster, the inner slope of the mass density profile and the total mass of the subhalo (see \citealp{2025ApJ...984..145M}). Then, for a given total mass, we can represent the lens efficiency by the fraction of mass enclosed, $M_{encl}/M_{sh}$, within the subimages (i.e., within one effective Einstein radius\footnote{The effective Einstein radius can be defined as half the separation between images (see Eq. 11 of \citealp{2025ApJ...984..145M}). The determination of the effective Einstein radius and the enclosed mass, obtained by solving the lens equation for the subhalo mass density profile, is described in Section~A.1 of \cite{2025ApJ...984..145M}.}).

Because of the very large magnifications close to the critical curve, effective Einstein radii are typically outside of the softening length region in TNG300. This is important because we do not need to extrapolate the profile in the innermost region. In fact, for typical macro magnifications, $\mu_{macro}=120$, changes in the innermost logarithmic slope between $m=0$ and $m=-2$ have a negligible impact in the lensing efficiency.

%\begin{comment}

\subsection{Scaling relations between the compactness of the subhaloes and their lensing efficiency. \label{sec:scaling}}

According to the results of  \cite{2024MNRAS.52711996H} and section \ref{sec:N_Q} there is a scaling relationship between the subalo mass, $M_{sh}$, and their maximum circular velocity, $V_{max}$, $q=V_{max}^3/M_{sh}$ (see also \citealp{2008MNRAS.391.1685S}). To explore the usefulness of this scaling to the study of the lensing properties of subhaloes, we have considered subhaloes with masses from $2\times 10^8 M_\odot$ to $1.5\times 10^9 M_\odot$ distributed in 4 mass bins and 10 velocity bins. For each one of these subhaloes we have calculated the effective Einstein ring radius under a typical macro magnification close to the critical curve ($\mu_{macro}=120$) and the fraction of enclosed mass at this radius,  $M_{encl}/M_{sh}$, which, as commented in section \ref{sec:softening}, gives us a good measure of the efficiency of the lensing induced by the subhalo. 

In Figure \ref{fig:encl_vs_vmax} (top panel) we can see a clear dependence of the fraction of enclosed mass with $V_{max}$, linear below a fraction of $80\%$ and then saturating till reaching the $100\%$ (point mass limit). However, this dependence is different for each mass bin. In the same Figure (bottom panel) we can see how the curves corresponding to each mass bin nicely match when a transformation $V_{max}'=V_{max}(M_{sh}'/M_{sh})^{0.29}$ is applied (we take as reference mass for the transformation, $M'_{sh}=2\times 10^8M_\odot$). This is very similar to the relationship $V_{max}'=V_{max}(M'_{max}/M_{max})^{1/3}$ introduced in section \ref{sec:N_Q}.  The analogy bewteen both transformations is reasonable, as the lensing efficiency is also defined in terms of the ratio between the enclosed density and other constant, the critical density for lensing: the Einstein radius occurs at the point where the enclosed mean density equals the critical density for lensing $\langle\rho(<R_{Einstein})\rangle/\rho_{c(lens)}=1$. However, these two scaling relations are not directly equivalent. The concentration parameter, $C_v$, is defined in terms of the mean three-dimensional density enclosed within $R_{max}$ whereas gravitational lensing depends on the projected mass distribution and the corresponding mean surface mass density. This distinction, together with the different mass definitions involved ($M_{max}$ and $M_{sh}$), may contribute to the small difference between the exponents 1/3 and 0.29. 

Then, from our experimental study of the lensing efficiency of subhaloes we can conclude that there is also an interesting self-similar scaling linking $V_{max}$ and $M_{sh}$ in terms of the quantity $q^*=V_{max}^{(1/0.29)}/M_{sh}$ (alike to
%to the one related to the definition of the concentration degree, 
$q$) that describes the lensing efficiency of a subhalo.  Consequently, we can focus our study on a set of subaloes of a unique mass bin with a range of $V_{max}$ values and then give the results in terms of the quantity $q^*=V_{max}^{(1/0.29)}/M_{sh}$, independent of the subhalo mass and approximately proportional to $q$. 

{Then, we can combine the probability of a given compactness (Figure \ref{fig:PDF_LOG10Q}) with the efficiency corresponding to this compactness (Figure \ref{fig:encl_vs_vmax}) to estimate the probability of achieving a given lensing efficiency from the distribution of TNG subhaloes. In doing so, for $\mu_{macro}=120$ we obtain a lensing efficiency greater than 60\%, 84\%, 90\% and 99\% for the 71\%, 48\%, 31\% and 21\%, respectively, of the TNG subhaloes.}

{In this context, it is interesting to compare these efficiencies with those of analytical NFW subhaloes. For typical values of the concentration parameter ($c_{NFW}=30$, \citealp{2025ApJ...978L...5B}) the lensing efficiency is very low even for magnification $\mu_{macro}=120$: $\lesssim$17\% for $M_{sh}=10^8 M_\odot$ and $\lesssim$0.2\% for $M_{sh}=10^6 M_\odot$. This explains the difficulty for a model based on NFW profiles to account for the presence of transient images as we move away from the critical curve. Considering highly truncated NFW profiles that may approximate the compactness of the numerical TNG profiles can partially alleviate this lack of efficiency\footnote{E.g. for $M_{sh}=10^6 M_\odot$, $c_{NFW}=20$ and $\mu=120$, a lensing efficiency of 46\% is obtained for a truncation parameter $\tau=1.7$ ($\tau$ is the ratio between the truncation radius, $r_t$, and the NFW scale radius, $r_s$: $\tau \equiv r_t/r_s$; see, e.g., \citealp{2009JCAP...01..015B}).}

{On the other hand, from the scale factor $V_{max}^{(1/0.34)}/M_{sh}$ experimentally determined it is possible to define generalized NFW profiles \citep{1996MNRAS.278..488Z} that match well the average shapes of the numerical TNG profiles \citep{2024MNRAS.52711996H} for $M_{sh}\gtrsim 10^8M_\odot$. We have used these extrapolated profiles to subhaloes of $M_{sh}\sim 10^6-10^8M_\odot$, directly verifying that the efficiency of the profiles in this mass range agrees with the expectations based on the scaling of the lensing efficiency ($V_{max}^{(1/0.29)}/M_{sh}$).}

\begin{figure}[h!]
\centering
\includegraphics[width=0.4\textwidth]{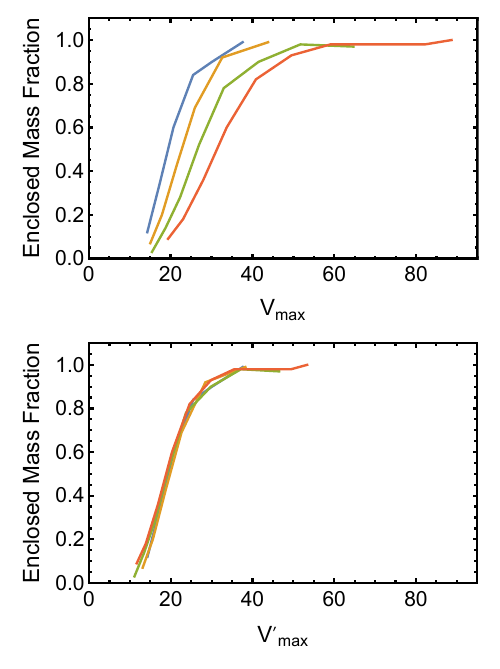}
\caption{Enclosed mass fraction within one effective Einstein radius vs. $V_{max}$ for $\mu_{macro}=120$. Top panel: different curves corresponding to different mass bins (color-coded as in Figure \ref{fig:PDF_LOG10V}). Bottom panel: the same curves after making the transformation, $V_{max}'=V_{max}(M_{sh}'/M_{sh})^{0.29}$. We take $M_{sh}'=2\times 10^8M_\odot$ (see text).}
\label{fig:encl_vs_vmax}
\end{figure}

\section{Methods}

\subsection{Fitting the histogram of image offsets from the critical curve}

We take as observational data to be fitted the histogram of images, $N_i(d_i)$, detected at distance, $d_i\pm \Delta d_i/2 $, from the critical curve (we take the values from Figure 3 of \cite{2025ApJ...978L...5B}).  From $N_i$ we define the statistics,

\begin{equation}
\label{eq:stats}
\chi^2(\mu_0,\sigma_y)=\sum_i{\left(\frac{N_{\rm i}-(\sigma_y/\langle\mu_i\rangle) A_{x_i}\, {p}_{\rm i}(\mu\ge\mu_0)}{\sqrt{N_{\rm i}}}\right)^2},
\end{equation}
where $p_{\rm i}(\mu\ge\mu_0)$ is the probability that an image present in the i-th bin has magnification equal or greater than a threshold, $\mu_0$ (notice that  $p_{\rm i}(\mu\ge\mu_0)= 1-{\rm CDF}_{\rm i}(\mu_0)$, where CDF is the Cumulative Distribution Function). $\sigma_y$ is the surface density of sources in the lensed galaxy (source plane), $\langle\mu_i\rangle$ the mean magnification of the bin, and $A_{x_i}$ the area of the bin (image plane) so that  $N_{0_i}=(\sigma_y/\langle\mu_i\rangle) A_{x_i}$ is the total number of sources of the lensed galaxy mapped (either with brightness above or below the threshold for detection) onto the bin.

In a first step to calculate $\chi^2(\mu_0,\sigma_y)$, we analytically determine for each value of $\mu_0$ the value of $\sigma_y$ that minimizes $\chi^2(\mu_0,\sigma_y)$,

\begin{equation}
\label{eq:sigma}
\sigma_y(\mu_0)=\frac{\sum_i(A_{x_i}/\langle\mu_i\rangle) p_{\rm i}(\mu\ge\mu_0)}{\sum_i\frac{\left((A_{x_i}/\langle\mu_i\rangle)p_{\rm i}(\mu\ge\mu_0)\right)^2}{N_{\rm i}}}.
\end{equation}
It is convenient to define the quantity $C_{0_i}=N_{0_i}\langle\mu_i\rangle/100$, which is the number of images at the bin for mean magnification 100. If the areas of the stripes corresponding to each bin are all equals, $A_{x_i}=A_x$, we can use $C_0=C_{0_i}$ as a convenient parameter for minimization,

\begin{equation}
\label{eq:stats2}
\chi^2(\mu_0,C_0)=\sum_i{\left(\frac{N_{\rm i}-C_0(100/\langle\mu_i\rangle)\, p_{\rm i}(\mu\ge\mu_0)}{\sqrt{N_{\rm i}}}\right)^2},
\end{equation}
and,
\begin{equation}
\label{eq:sigma2}
C_0(\mu_0)=\frac{\sum_i(100/\langle\mu_i\rangle) p_{\rm i}(\mu\ge\mu_0)}{\sum_i\frac{\left((100/\langle\mu_i\rangle)p_{\rm i}(\mu\ge\mu_0)\right)^2}{N_{\rm i}}}.
\end{equation}
Notice that $C_0(\mu_0)$ gives us the total number of images in the bin that for a given magnification, $\mu_0$, results in the observed $N_i$ images. 
\subsection{Re-binning the histogram into two bins: in- and out-critical curve regions}

As commented in the introduction, one of the most striking observational features of the transients observed close to the Dragon Arc is the 24:9 skewness between the number of images at the in- and out-critical curve regions \citep{2025ApJ...978L...5B}. To fit this skewness we re-bin the histogram of image offsets with respect to the critical curve into these two regions, with $N_{\rm in}$ and $N_{\rm out}$ images, respectively. Taking into account that the areas and mean magnifications are the same in both regions/bins, we have $N_0 = N_{0,\rm in} = N_{0,\rm out} = (\sigma_y / \langle \mu \rangle) A_x$, and the relation simplifies to

\begin{equation}
\label{eq:stats2}
\begin{split}
\chi^2(\mu_0,N_0)&=\left(\frac{N_{\rm in}-N_0\, p_{\rm in}(\mu\ge\mu_0)}{\sqrt{N_{\rm in}}}\right)^2\\
&+\left(\frac{N_{\rm out}-N_0\, p_{\rm out}(\mu\ge\mu_0)}{\sqrt{N_{\rm out}}}\right)^2,
\end{split}
\end{equation}
and the value of $N_0$ that minimizes $\chi^2(\mu_0,N_0)$ is,

\begin{equation}
\label{eq:n0}
N_0(\mu_0)=\frac{p_{\rm in}(\mu\ge\mu_0)+p_{\rm out}(\mu\ge\mu_0)}{\frac{\left(p_{\rm in}(\mu\ge\mu_0)\right)^2}{N_{\rm in}}+\frac{\left(p_{\rm out}(\mu\ge\mu_0)\right)^2}{N_{\rm out}}}.
\end{equation}

With this choice, $\mathrm{dof}=0$. Provided the data lie within the range of the model, $\chi^2_{\min}=0$ can be attained. However, since the two data constraints are not independent as functions of $(N_0,\mu_0)$, such a solution is not unique but forms a one-parameter family, $N_0(\mu_0)$, i.e., the fit is degenerate and only one combination of $N_0$ and $\mu_0$ is constrained.

\subsection{$p_i(\mu)$ calculations for a population of stars alone or subhaloes alone\label{sec:PDF}}

According to Eqs.~\eqref{eq:stats} and \eqref{eq:stats2}, to fit the histogram of image offsets with respect to the critical curve, we need to calculate $ p_i(\mu)$ for each bin/stripe at distance $d_i$. As detailed in appendix \ref{sec:alone}, for the i-th bin we  consider $M$ regularly spaced distances $d_{ij}$, within the stripe/bin. If $\bar\mu_{ij}(d_{ij})$ are the macro-magnifications induced by the cluster at these distances, we calculate the PDF of the strip/bin as the average of the PDFs of a population of stars or subhaloes at macro-magnification $\bar\mu_{ij}$, $p^{\bar\mu_{ij}}_{m}(\mu)$, weighted by the probability of this macro-magnification, $p_{\rm cl}(\bar\mu_{ij})$,

\begin{equation}
\label{eq:M}
p_i(\mu)\propto \sum_{j=1}^{M} p^{\bar\mu_{ij}}_{\rm m}(\mu)  p_{\rm cl}(\bar\mu_{ij}).
\end{equation}
To estimate the macro-magnifications,  $\bar \mu_{ij}(d_{ij})$, we take as a reference the intersection of the critical curve with the Dragon Arc in the region labeled B in Figure 1 from \cite{2025ApJ...978L...5B} (see appendix \ref{sec:alone}). For the cluster PDF, $p_{\rm cl}(\bar\mu_{ij})$, the  asymptotic limit for high magnification holds:  $p(\mu)\propto \mu^{-3}$ (see Appendix \ref{sec:alone}). 

Finally, we calculate $p^{\bar\mu_{ij}}_{\rm m}(\mu)$ from microlensing magnification maps (see appendix \ref{sec:alone}), using the Inverse Polygon Mapping technique \cite{2006ApJ...653..942M,2011ApJ...741...42M}.

\subsection{$p_i(\mu)$ calculations for a mixed population of stars and subhaloes \label{sec:PDFpop}}

The combined action of a mixed population of stars and subhaloes is challenging to simulate. Given the very different scaling of the Einstein radii of subhaloes and stars (scale factor ratio:  $\sqrt{M_{sh}/M_*}$), a statistically significant single magnification map should have at once a large size (to include many subhaloes) and a high resolution (to adequately sample the stellar caustic networks). This would result in a map with an enormous, non affordable,  number of pixels. To handle with this problem, we consider many realizations (typically between 10 and 500) of the mixed distribution of stars and subhaloes and calculate a magnification map for each one of the realizations restricted to a region with size and resolution matching the requirements for the stars. Notice that owing to the small number density of subhaloes their gravitational contribution can be implemented as an external shear, $\gamma_{ext}$, calculated for each realization (see appendix \ref{sec:mixed}).

In a second step, we average the probability density functions of the magnification maps\footnote{As the magnification of the different sub-regions are subject to very large fluctuations,  we first calculate the histogram of $\mu_{ext}$, $N(\mu_{ext})$, from a large number of realizations and weight with this histogram the average of individual PDFs spanning all the range of magnifications just to a threshold, $N_0$, $N(\mu_{ext})\ge N_0$ (see appendix \ref{sec:mixed}).}. This is similar to averaging a large number of sub-regions randomly drawn from a single, very large magnification map\footnote{Notice that with this procedure the spatial resolution of the magnification maps of the mixed population, which includes subhaloes, is better than the size of the AGB and RGB stellar discs.} with the advantage of the statistical independence.

\FloatBarrier

\section{Results}

\subsection{Reproducing the 24:9 skewness (fit to the offset histogram re-binned in two bins). Point mass case (stars).}

According to Figure 3 from \cite{2025ApJ...978L...5B}, images are observed in a region between $\sim -3000$ and $\sim 3000\rm\, pc$ enclosing the critical curve, which corresponds to  $\pm 0.6$ arcseconds and to magnifications of $\sim \pm 60$. For the minimum separation from the critical curve, we take the central values of the innermost bins of \cite{2025ApJ...978L...5B}, which are $\sim \pm 250\rm\, pc$, and correspond to  macro magnifications $\sim \pm 800$. Also,  from \cite{2025ApJ...978L...5B} we adopt $N_{in}=24$ and $N_{out}=9$.

\subsubsection{Results for 1\% of fraction of mass in point mass  microlenses: $\chi^2(\mu_0)$ and $\chi^2(N_0)$. Comparison with Broadhurst et al. (2025).}

We start considering the case of point mass microlenses with a contribution to the total convergence $\kappa=\alpha\kappa_{total}$ in the area under consideration. In first place, we take $\alpha=0.01$ to compare with \cite{2025ApJ...978L...5B}. Thus, following the steps described in the methods section, we average $2 \times 100$ PDFs ($M=100$ in Eq.~\eqref{eq:M}), to evaluate $p_{\rm in,out}(\mu)$ and $p_{\rm in,out}(\mu\ge\mu_0)=1-{\rm CDF}_{\rm in,out}(\mu_0)$, which are shown in Figure \ref{fig:pdfcdf_001_new}. As expected, for high magnifications $p_{\rm in}>p_{\rm out}$.

\begin{figure}[h!]
\centering
\includegraphics[width=0.4\textwidth]{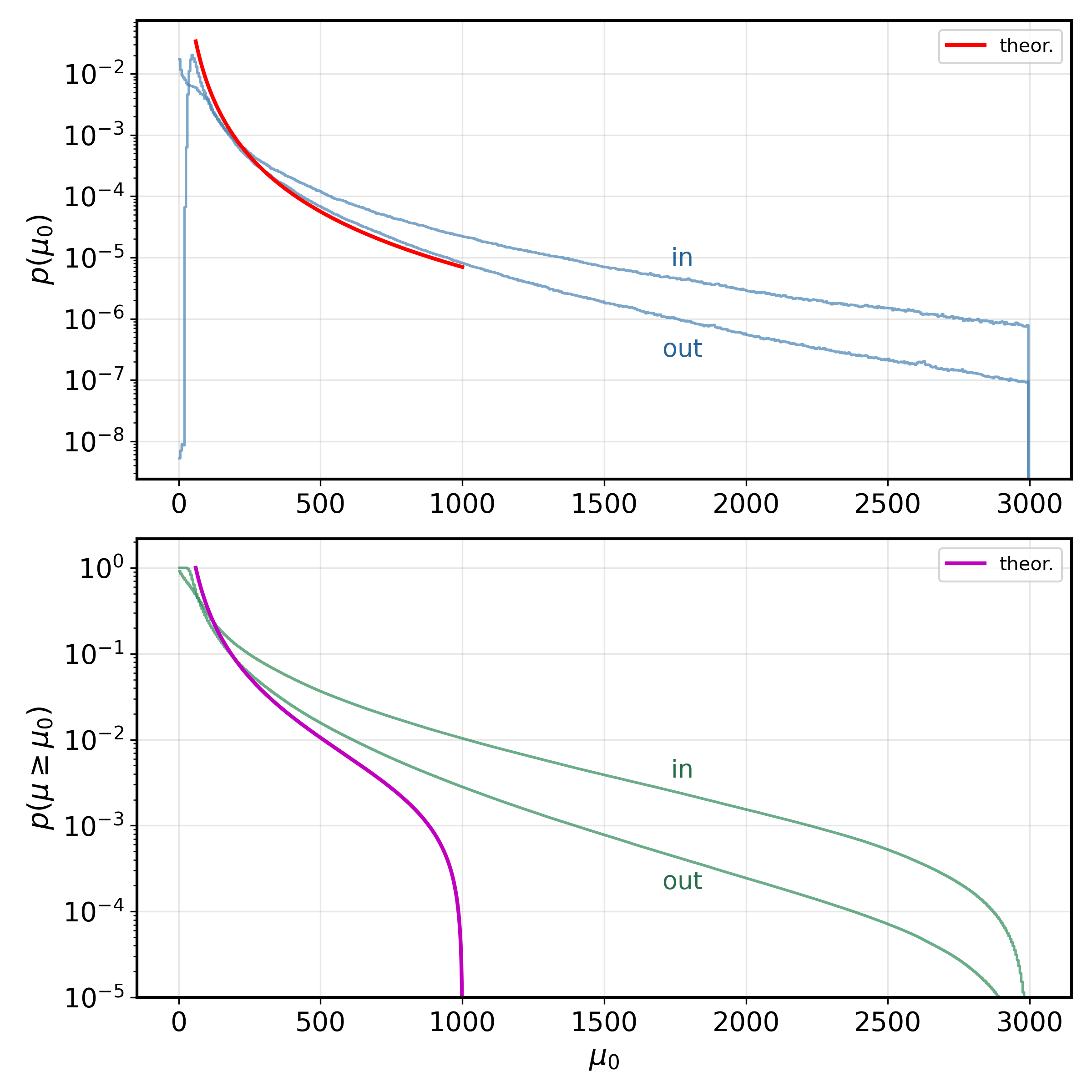}
\caption{$p(\mu_0)$ and $p(\mu\ge\mu_0)$ probability distributions for point-mass microlenses contributing 1\% to the total mass (mass fraction $\alpha = 0.01$). Thin curves correspond to the in- and out-critical curve cases (in-critical probability distributions, $p(\mu_0)$ and $p(\mu\ge\mu_0)$, are greater than the out-critical ones for large magnifications). Thick curves are calculated for the theoretical case without substructure. }
\label{fig:pdfcdf_001_new}
\end{figure}

An exact matching ($\chi^2=0$) of the adopted two-bin model is obtained for $\mu_0=628$ ($N_0=954$). Inserting in Eqs.~\eqref{eq:stats2} and \eqref{eq:n0} the PDFs we derive  the curves: $N_0(\mu_0)$, $\chi^2(\mu_0)$ and $\chi^2(N_0)$ (see Figure \ref{fig:chi2_001_new}). As it can be seen in Figure \ref{fig:chi2_001_new} (upper panel), $\chi^2=\chi^2_{min}+1$ is reached for magnification thresholds between 313 and 1178, which correspond to a total (magnified either above or below the threshold for detection) number of sources mapped onto the bin between $N_0=283$ and 3586. In agreement with \cite{2025ApJ...978L...5B}, the magnification threshold range includes the case for luminous red giant and bright AGB stars  with absolute magnitudes in the $-8<M<-6$ range in the source galaxy\footnote{Assuming a distance modulus of 43.27, a small K correction and a limiting magnitude of 28.75 for the F200W filter at JWST.}.

\begin{figure}[h!]
\centering
\includegraphics[width=0.4\textwidth]{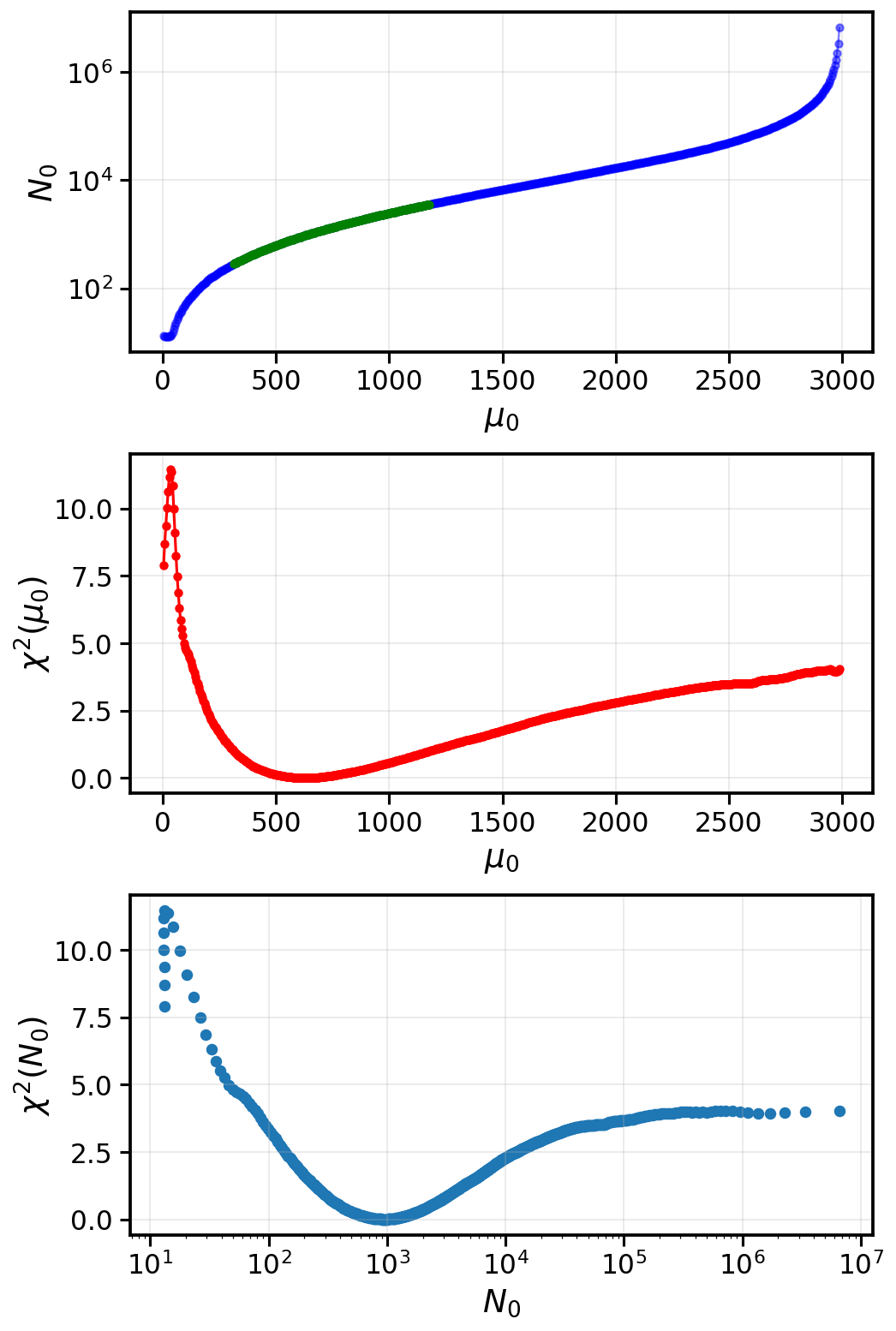}
\caption{Results of the in- and out-critical number of images fitting for the point-mass case and mass fraction $\alpha = 0.01$: $N_0(\mu_0)$ (upper panel), $\chi^2(\mu_0)$ (middle panel) and $\chi^2(N_0)$ (lower panel).}
\label{fig:chi2_001_new}
\end{figure}

In general our results are consistent with \cite{2025ApJ...978L...5B} although they infer larger values for the magnification of the transient images, $\mu_0\sim 1000 - 3000$. This shift towards larger magnifications is likely related to the use by \cite{2025ApJ...978L...5B} of mean macro-magnifications $\mu_{macro}\sim\pm 200$, which are larger than those of our model. If we back-map to the source plane the stripe around the critical curve where the images are observed (from $\mu_{macro}= 60$ to $800$, for outside to the caustic images), we obtain a mean macro-magnification  $\langle \mu_{macro}\rangle= 111$\footnote{This value is not very sensitive to the inner distance to the critical curve, as the mean between $\mu_{macro}=60$, which is the macro magnification at 3000 pc from the critical curve, and the magnification at the critical curve, $\mu_{macro}=\infty$, is $\langle\mu_{macro}\rangle=119$.}. In fact, if we take the limits of the macro-magnification between 100 and 1000 (with a mean macro-magnification of 181, closer to the value of 200 taken as reference by \citealp{2025ApJ...978L...5B}) we find the best fit at a magnification $\mu_0=1093$ in better agreement with \cite{2025ApJ...978L...5B}. 

From $N_0$ we can also make an estimate of the density of sources at the imaged galaxy. If we consider that the stripe around the critical curve where the images are observed has an area of $2\times A_x \sim2 \times6$ arcsec$^2$ and a mean macro-magnification of $\langle\mu_{macro}\rangle=111$, we obtain, at the source plane densities, $\sigma_y\sim 2\times N_0/(2\times A_x/\langle\mu\rangle)$, relatively low,  between $\sim 7\times10^{-5}\,\rm pc^{-2}$ and $\sim 9\times10^{-4}\,\rm pc^{-2}$. 
These values are compatible with the  fraction of stars luminous enough to be detected, $-8<M_{\rm F200W}<-6$, in a spiral galaxy with a stellar surface density of $\Sigma_\star\sim10$--$100\,M_\odot\,{\rm pc}^{-2}$, which implies $\sim10^{-6}$--$10^{-4}$ such stars per solar mass of stars formed, consistent with the numbers of luminous AGB stars expected from stellar population models \citep{2007A&A...462..237G,2017ApJ...835...77M} and with the stellar population adopted for the Dragon Arc \citep{2025ApJ...978L...5B}.

\subsubsection{Results for other values of the fraction of mass in point mass microlenses: $\chi^2(\mu_0,\alpha)$ and $\chi^2(N_0,\alpha)$.}

To explore the possibility of reproducing the observed skewness for different fractions of mass in microlenses, $\alpha$, we have calculated $\chi^2(\mu,\alpha)$ and $\chi^2(N_0,\alpha)$ for $\alpha=0.00125, 0.0025, 0.005, 0.01, 0.02, 0.04$. 

In Figure \ref{fig:contour_mu} we plot the $\chi^2(\mu,\alpha)$ function obtained combining the $\chi^2(\mu)$ corresponding to the different values of $\alpha$. An exact matching of the required 24:9 skewness between inside and outside with respect to the critical curve images is possible for all the explored range in $\alpha$. The region corresponding to a 68\% confidence interval ($\chi^2=\chi^2_{min}+2.30$ for two parameters) includes a wide range in magnification, $500\lesssim \mu_0 \lesssim 2000$.

In Figure \ref{fig:contour_n0} we plot the $\chi^2(N_0,\alpha)$ function. In this case, the number of observed images (and the skewness) implies lower bounds on the total number of images (either below and above the detection limit) in the $ 3\times 10^2 \lesssim N_0\lesssim10^4$ range for magnifications $ 500 \lesssim\mu_0 \lesssim 2000$. These values of $N_0$ correspond to densities of sources at the lensed galaxy  $ 6\times10^{-5}\,\rm pc^{-2}\lesssim\sigma_y\lesssim 2\times10^{-3}\,\rm pc^{-2}$. 

In summary, in addition to the general coincidence with \cite{2025ApJ...978L...5B} for point masses with $\alpha=0.01$, we have shown that the observed skewness can be reproduced not just for this value but for a wide range of reasonable values of the fraction of mass in microlenses.

\begin{figure}[h!]
\centering
\includegraphics[width=0.45\textwidth]{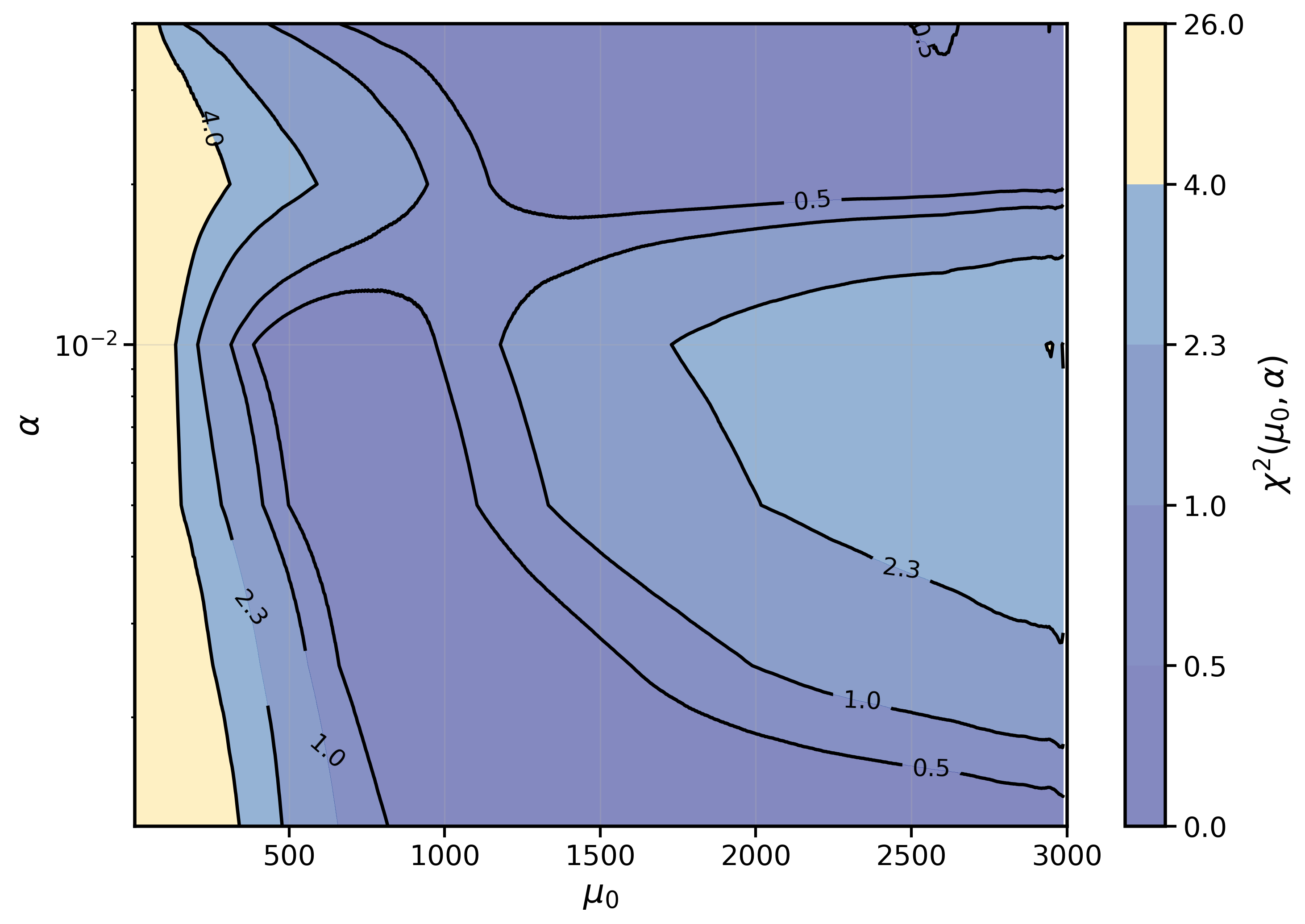}
\caption{Goodness of fit, $\chi^2(\mu_0,\alpha)$, between the observed numbers of transient images inside and outside the critical curve and those predicted by a model of a population of point-mass microlenses (stars). $\mu_0$ is the magnification of the transient images and $\alpha$ is the mass fraction in microlenses (see text). }
\label{fig:contour_mu}
\end{figure}

\begin{figure}[h!]
\centering
\includegraphics[width=0.45\textwidth]{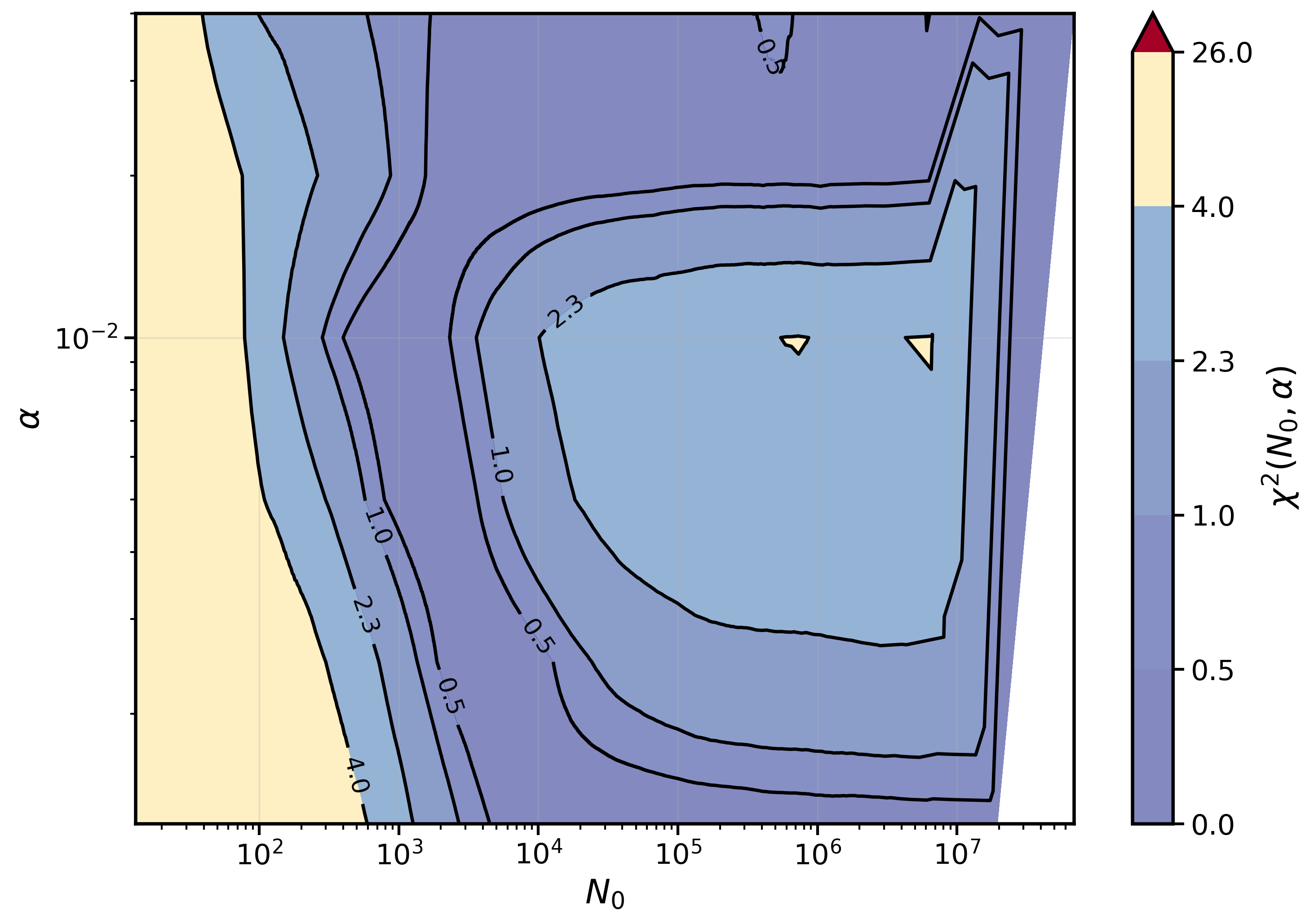}
\caption{Goodness of fit, $\chi^2(N_0,\alpha)$, between the observed numbers of transient images inside and outside the critical curve and those predicted by a model of a population of point-mass microlenses (stars). $N_0$ is the total number of source stars of the lensed galaxy mapped into the regions on each side of the critical curve (detected or not), and $\alpha$ is the mass fraction in microlenses (see text).}
\label{fig:contour_n0}
\end{figure}

\FloatBarrier

\subsection{Reproducing the 24:9 skewness (fit to the offset histogram re-binned in two bins). TNG subhaloes case. Impact of the subhaloes compactness (using $V_{max}$ as a proxy for compactness): $\chi^2(\mu_0,V_{\rm max})$, and $\chi^2(N_0,V_{max})$.\label{sec:2TNG}}

\begin{figure}[h!]
\centering
\includegraphics[width=0.45\textwidth]{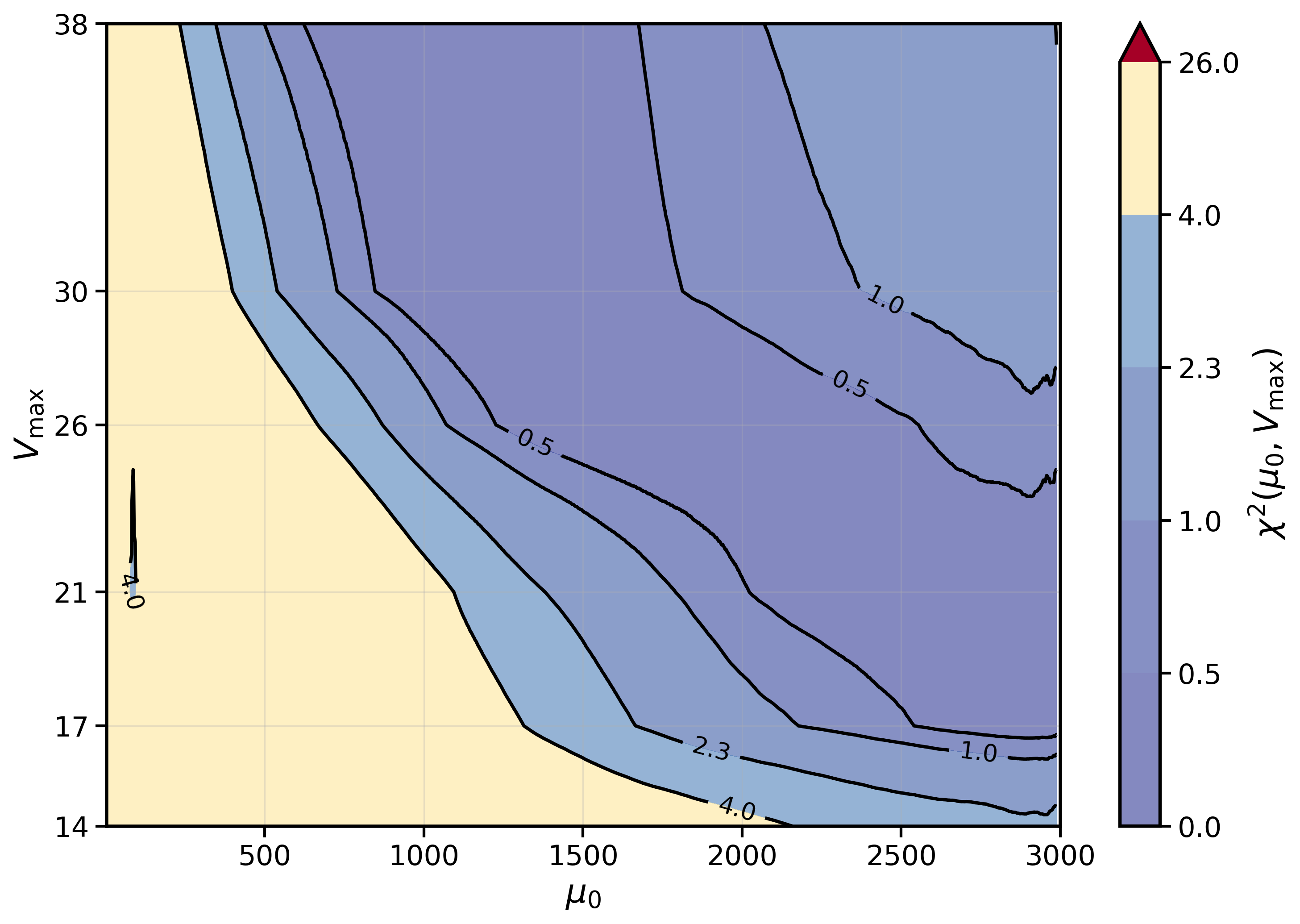}
\caption{Goodness of fit, $\chi^2(\mu_0,V_{\rm max})$, between the observed numbers of transient images inside and outside the critical curve and those predicted by a model of a population of subhaloes of different concentrations. $\mu_0$ is the magnification of the transient images and $V_{\rm max}$ is the maximum circular velocity of the subhaloes, a proxy for concentration at fixed subhalo mass, here adopted as $\sim2.3 \times 10^8\,M_\odot$ (see text).}
\label{fig:vmaxcontour_mu}
\end{figure}

\begin{figure}[h!]
\centering
\includegraphics[width=0.45\textwidth]{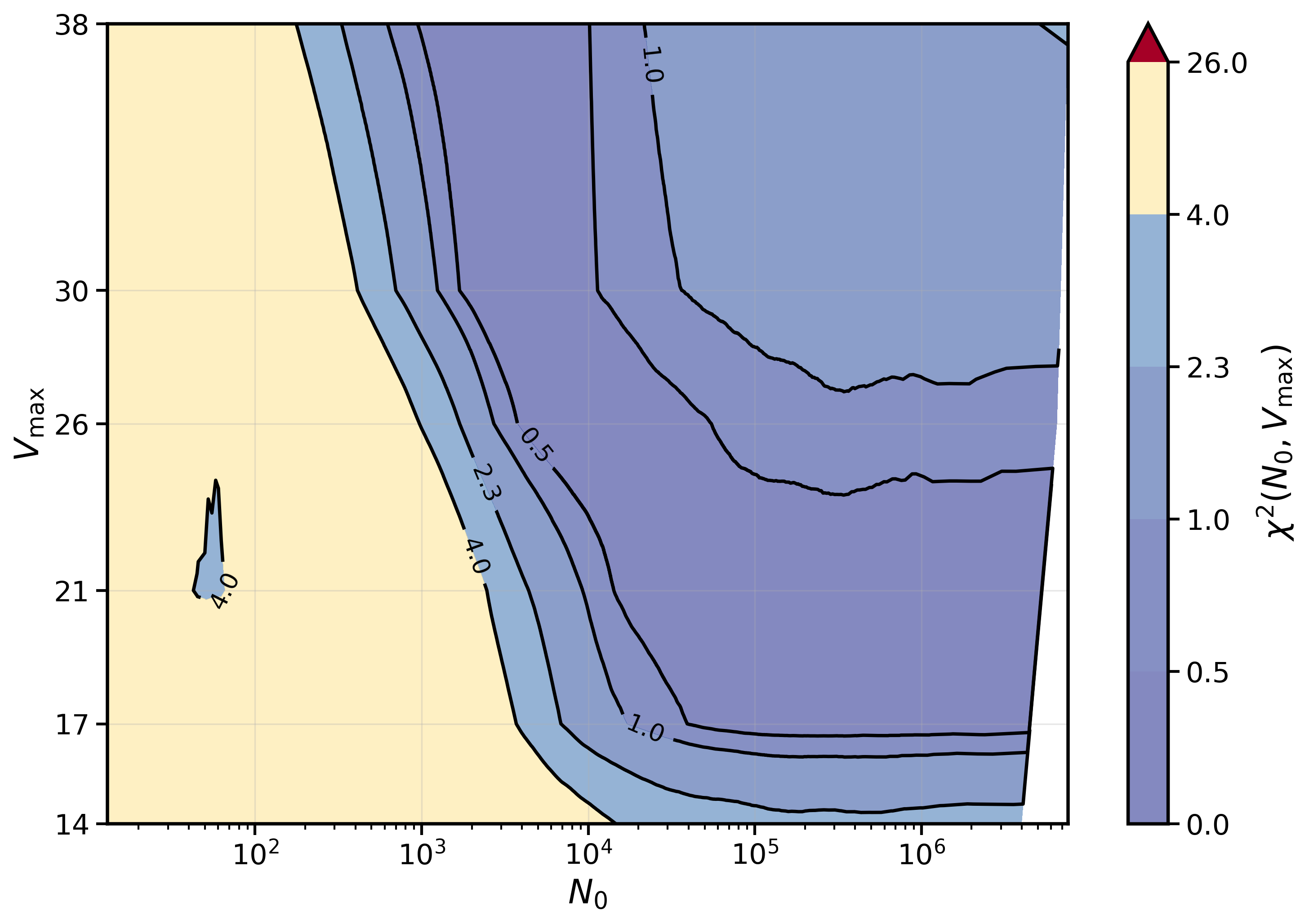}
\caption{Goodness of fit, $\chi^2(N_0,V_{max})$, between the observed numbers of transient images inside and outside the critical curve and those predicted by a model of a population of subhaloes of different concentrations.  $N_0$ is the total number of source stars of the lensed galaxy mapped into the regions on each side of the critical curve (detected or not), and $V_{\rm max}$ is the maximum circular velocity of the subhaloes, a proxy for concentration at fixed subhalo mass, here adopted as $\sim2.3 \times 10^8\,M_\odot$ (see text).}
\label{fig:vmaxcontour_n0}
\end{figure}

\FloatBarrier

%\end{comment}

In this section, we test the possibilities of representative TNG subhaloes selected at different compactness values to reproduce the observed 24:9 skewness. We defer the study of a complete TNG population of subhaloes weighted by their relative abundance (in terms of their compactness) to Section \ref{abundances}.

In principle, the mass density profiles of the subhaloes can be reasonably classified by their mass and maximum circular velocity: ($M_{sh}$,$V_{max}$). Thanks to the scaling self-similarity (see section \ref{sec:scaling} and Figure \ref{fig:encl_vs_vmax}) that links lensing efficiency with the factor $q^*=V_{max}^{1/0.29}/M_{sh}$, we can limit the study to subhaloes of the same mass but different $V_{max}$ and then extend the results to subhaloes with different masses using the factor $q^*$. Thus, we have considered subhaloes with $V_{max}$ from 14.3 to 37.6$\rm\, km\,s^{-1}$, which is the full velocity range corresponding to the lowest mass bin ($M_{sh}\sim 2.06 \times 10^8 M_\odot$) defined in our study of TNG data.

The results of applying Eq.~\eqref{eq:stats2} to the PDFs corresponding to these subhaloes 
%(see appendix \ref{app:PDFs}) 
are shown in Figures \ref{fig:vmaxcontour_mu} and \ref{fig:vmaxcontour_n0}. There are exact solutions for all $V_{max}$ except for the minimum value $V_{max}=14.4\rm\,km\,s^{-1}$, which,  nevertheless, leads to a statistically reasonable fit at 68\% of C.L.  There is an anti-covariance between $V_{max}$ and $\mu_0$: while for the highest values of $V_{max}$ it is possible to achieve the required skewness for $\mu_0\gtrsim 500$, for the lowest values the magnification must be $\mu_0\gtrsim 2000$. Consequently (see Figure \ref{fig:vmaxcontour_n0}) for large values of $V_{max}$ we have a range $300\lesssim N_0 \lesssim 10^4$ (corresponding to the source densities, $6\times 10^{-5} \lesssim \sigma_y\lesssim 2\times 10^{-3} $) when $500\lesssim\mu_0\lesssim 2000$, while for small values we have $N_0\gtrsim 10^4$. This implies that for highly concentrated subhaloes we can explain the observations either with a relatively small number of bright sources or with a larger number of faint sources. However, for low concentration subhaloes we need to consider a larger number of sources independently of their brightness (because a less probable high magnification is required to explain the skewness).

Thus, we can conclude that numerical TNG profiles can give rise, in a large range of values of $V_{max}$, to the skewness between inside and outside of the critical curve images observed in the Dragon Arc. These results are obtained for $M_{sh}\sim 2.06 \times 10^8 M_\odot$. If we want to consider other values of the mass $M'_{sh}$ we just need to shift $V_{max}$ according to, $V_{max}'=V_{max}(M_{sh}'/2.06 \times 10^8 M_\odot)^{0.29}$.

\FloatBarrier

%\end{comment}
\subsection{Fit to the full offset histogram: $\chi^2(\mu_0,\alpha)$ and $\chi^2(C_0,\alpha)$. Point mass case (stars).}

After considering the global 29:4 asymmetry between the in and out to the critical curve transient-images, we now study the fitting to the observed distribution of image offsets with respect to the critical curve.

In Figure \ref{fig:chi2_contour_mu_histo} we show the $\chi^2(\mu_0,\alpha)$ obtained fitting Eq.~\eqref{eq:stats} to the offset histogram for point masses (very compact subhaloes also match this consideration) and fractions of mass in micro-lenses: $\alpha=0.04, 0.02,0.01, 0.005, 0.025, 0.0125$. At $\alpha\sim 0.02$ there is a saddle point connecting two relative minima. The deepest one with $\chi_{min}^2 \lesssim 9$ and its surroundings correspond to low values of the magnification, $\mu_0=128$, difficult to reconcile with the detection of RGB and AGB stars. This minimum is also related to a small number of images, $C_0=20$\footnote{$C_0$ is the total number of sources mapped onto the stripe for $\mu_{macro}=100$, detected or not.}, in each stripe/bin.  If we consider that each of the stripes used to define the bins of the histograms of image offsets, has a surface $ A_{x_i} \sim 0.125 \times12$ arcsec$^2$ we obtain at the source plane densities,  $\sigma_y\sim  C_0/(A_{x_i}/100)=2 \times 10^{-5}\rm\,pc^{-2}$. 

At $\alpha\sim 0.02$, a second, more interesting, relative minimum ($\chi^2_{\rm min}\lesssim 12$) appears for large magnifications, $\mu_0\gtrsim2000$.
From this minimum, we estimate a lower limit $\alpha\gtrsim 0.01$ ($0.008$) at 68\% (90\%) C.L.
The 68\% C.L. region corresponds to magnifications, $750\lesssim\mu_0\lesssim 3000$,
consistent with those expected for RGB and AGB stars. However, large magnifications correspond to lower probability and, as we can check in Figure \ref{fig:chi2_loglog_perfect_histo}, are associated with higher values of $C_0$ and hence of the density of sources in the lensed galaxy, $\sigma_y$. Specifically, for $500 \lesssim \mu_0 \lesssim 2000$ we have $60 \lesssim C_0 \lesssim 10^4$, which correspond to densities of sources at the lensed galaxy of $5\times10^{-5}\rm\, pc^{-2} \lesssim \sigma_y\lesssim 8\times10^{-3}\rm\, pc^{-2}$.

Avoiding, extreme values of $\mu_0$ and $\sigma_y$, we show in Figure \ref{fig:chi2_histo} a representative good fit ($\chi^2= 12.4$, see Model 1 in Table \ref{tab:resultados}) for $\alpha=0.02$ and $\mu_0=1698$. As it can be seen in the Figure, the modeled histogram reproduces quite well the global skewness. The centroid of the observed distribution of images is $-0.76\pm0.23\rm\,kpc$ and with our "best fit" we obtain $-0.79\pm0.19\rm\,kpc$. We also predict a large spread of the offset distribution with a ratio $FWHM_{observed}/FWHM_{model}=1.3$. Consequently, differently from \cite{2025ApJ...978L...5B}, our simulations provide a reasonably good match to the data for point mass micro-lenses, leaving open the possibility that stars (or a population of any kind of highly concentrated objects) can explain the observed distribution of image offsets.

\begin{figure}[h!]
\centering
\includegraphics[width=0.45\textwidth]{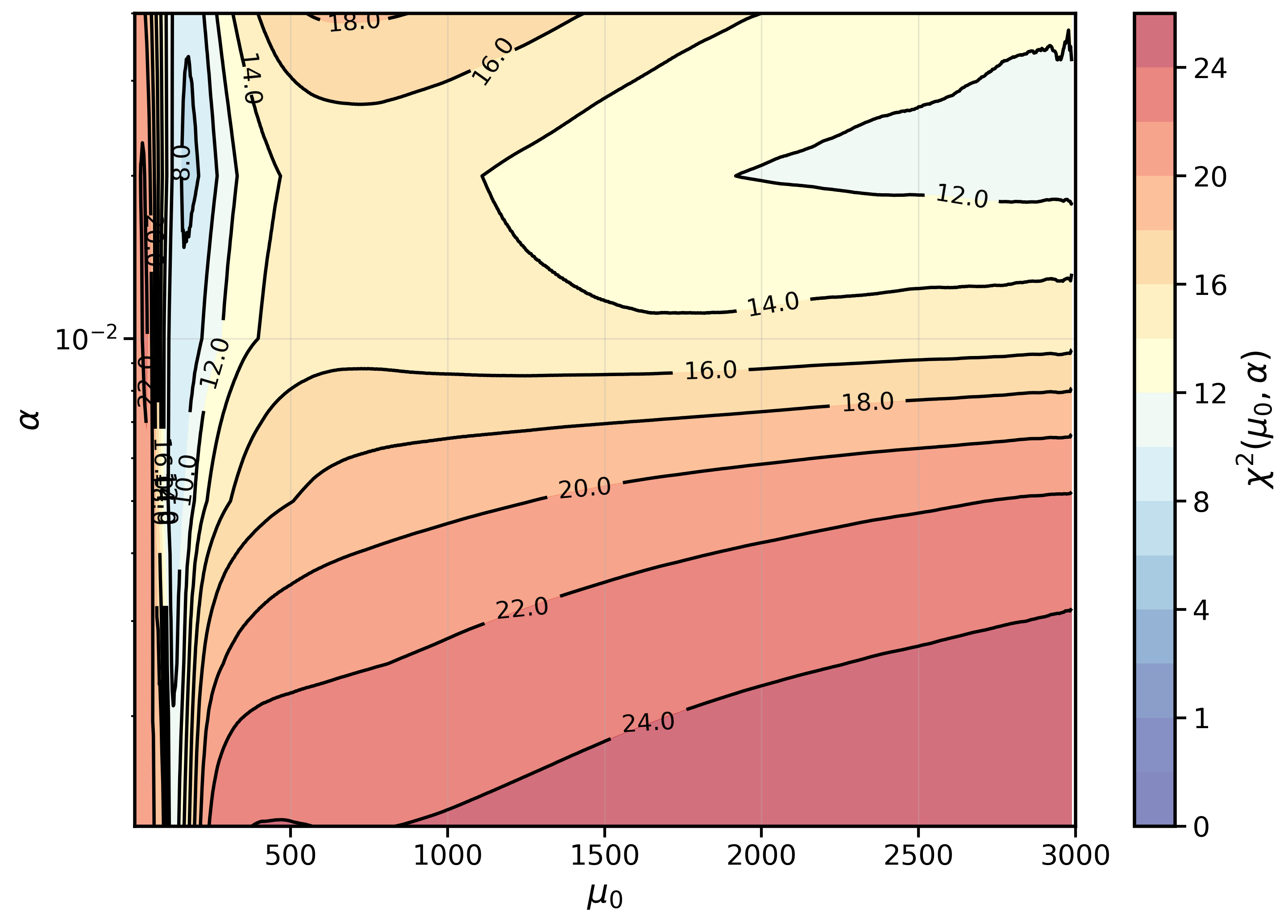}
\caption{Goodness of fit, $\chi^2(\mu_0,\alpha)$, between the histogram of transient-image offsets from the critical curve and the offsets predicted by a model of a population of point-mass microlenses (stars or point-mass subhaloes). $\mu_0$ is the magnification of the transient images and $\alpha$ is the mass fraction in microlenses (see text).}
\label{fig:chi2_contour_mu_histo}
\end{figure}

\begin{figure}[h!]
\centering
\includegraphics[width=0.45\textwidth]{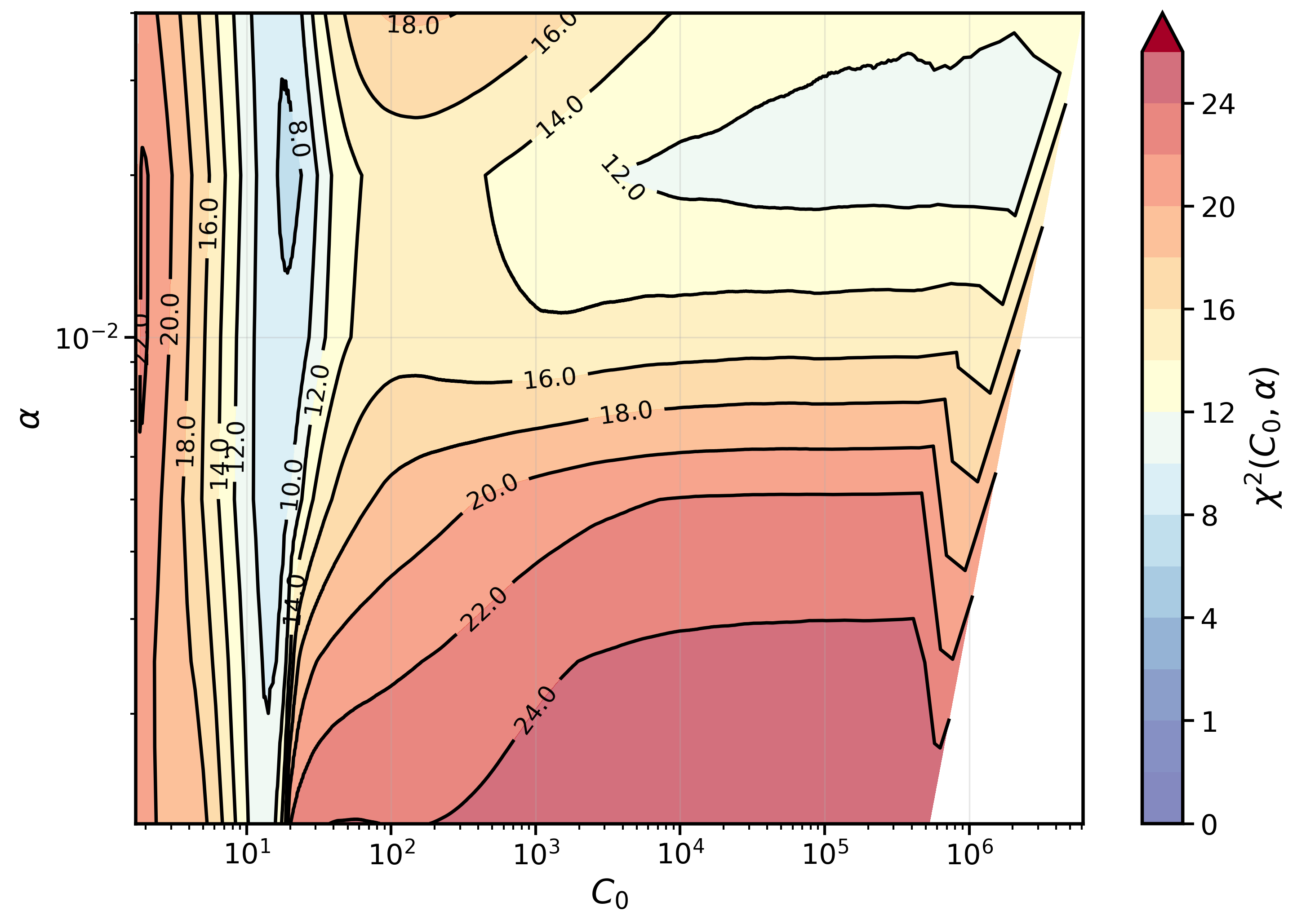}
\caption{Goodness of fit, $\chi^2(C_0,\alpha)$, between the histogram of transient-image offsets from the critical curve and the offsets predicted by a model of a population of point-mass microlenses (stars or point-mass subhaloes). $C_0$ is the total number of source stars of the lensed galaxy mapped into the region corresponding to one bin for $\mu_{macro}=100$ (detected  or not), and $\alpha$ is the mass fraction in microlenses (see text).}
\label{fig:chi2_loglog_perfect_histo}
\end{figure}

\begin{figure}[h!]
\centering
\includegraphics[width=0.45\textwidth]{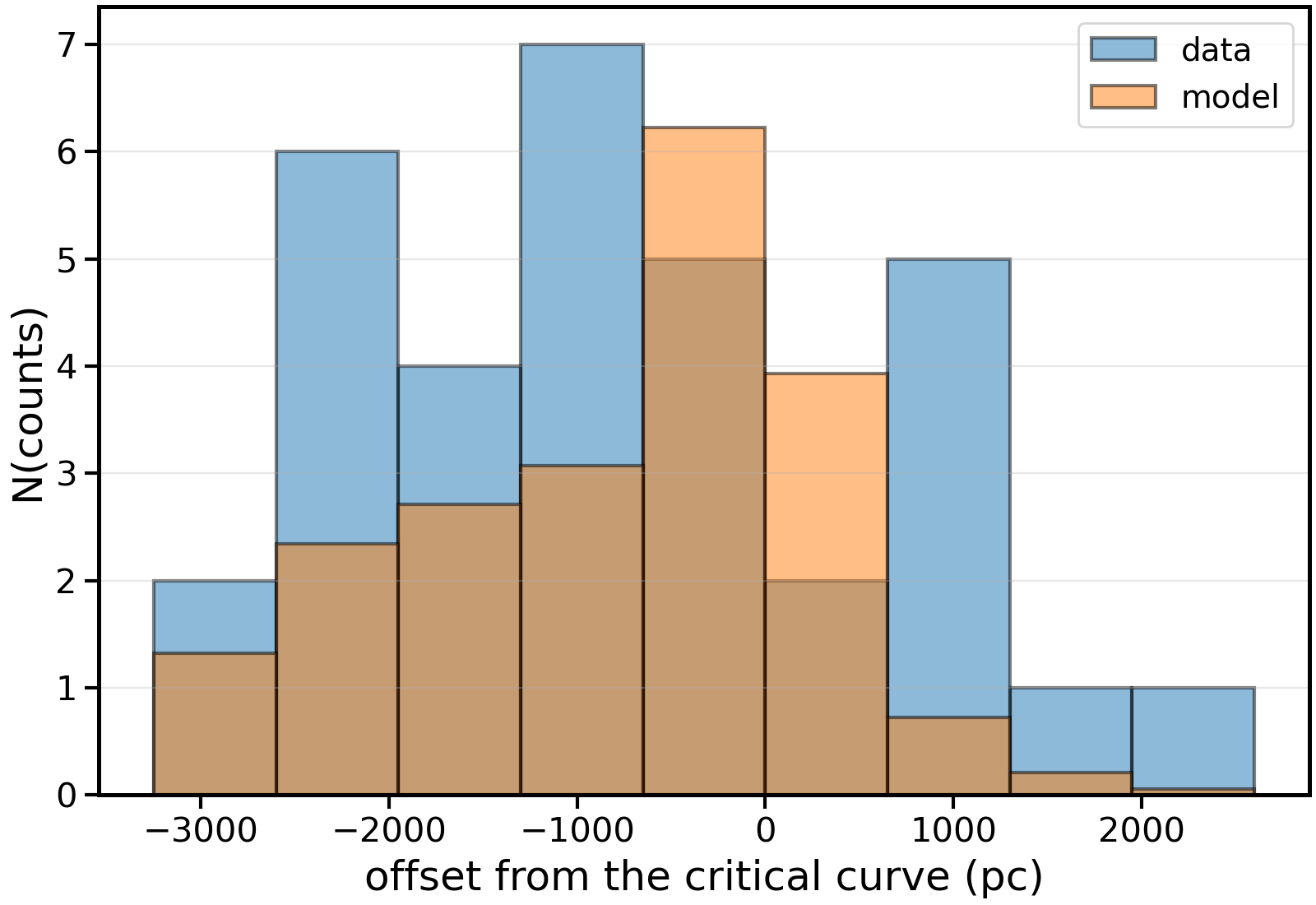}
\caption{Histogram of transient-image offsets from the critical curve and fit by a model of a population of point-mass microlenses with fraction of mass $\alpha=0.02$ and magnification $\mu_0=1698$ (see text).}
\label{fig:chi2_histo}
\end{figure}

%\FloatBarrier

\subsection{Fit to the full offset histogram. TNG subhaloes case. Impact of the subhaloes compactness (using $V_{max}$ as a proxy): $\chi^2(\mu_0,V_{max})$ and $\chi^2(C_0,V_{max})$.}

In this section, we test the possibilities of TNG subahloes to fit the histogram of image offsets respect to the critical curve. The goal is to study the impact of the subhalo compactness. As in section \ref{sec:2TNG} we  take advantage of the self-similar scaling of the subhaloes distribution to limit the study to subhaloes of a mass bin ($M_{sh}\sim 2.06 \times 10^8 M_\odot$) with $V_{max}$ in the 14.3 to 37.6$\rm\, km\,s^{-1}$ range. We fix $\alpha=0.02$, which corresponds to the best fit of the point mass case.

In Figure \ref{fig:chi2_vmax_contours_mu_h} we present $\chi^2(\mu_0,V_{max})$.  Leaving aside the deep valley for relatively low magnifications, we find for $\mu_0\gtrsim 750$ a plateau with $\chi^2\lesssim 13$ for $V_{max}\gtrsim 27\rm\, km\,s^{-1}$. At 68\% (90\%) C.I. there are solutions for $V_{max}\gtrsim 22\rm\, km\,s^{-1}$ ($V_{max}\gtrsim 18\rm\, km\,s^{-1}$). According to Figure \ref{fig:chi2_loglog_perfect_vmax_h} for $750\lesssim\mu_0\lesssim 2000$ we find $10^2\lesssim C_0\lesssim 10^4$, which corresponds to $ 8\times10^{-5} \lesssim\sigma_y\lesssim 8\times10^{-3}$. In Figure \ref{fig:mu_chi2_plot_025} we show the fit for $V_{max}=30\rm\,km\,s^{-1}$. As can be seen, the fit is comparable to the one obtained for the point mass case (Figure \ref{fig:chi2_histo}), reproducing the global off-centering and width of the histogram of transient image offsets with respect to the critical curve (see Model 2 in Table \ref{tab:resultados}).

\begin{figure}[h!]
\centering
\includegraphics[width=0.45\textwidth]{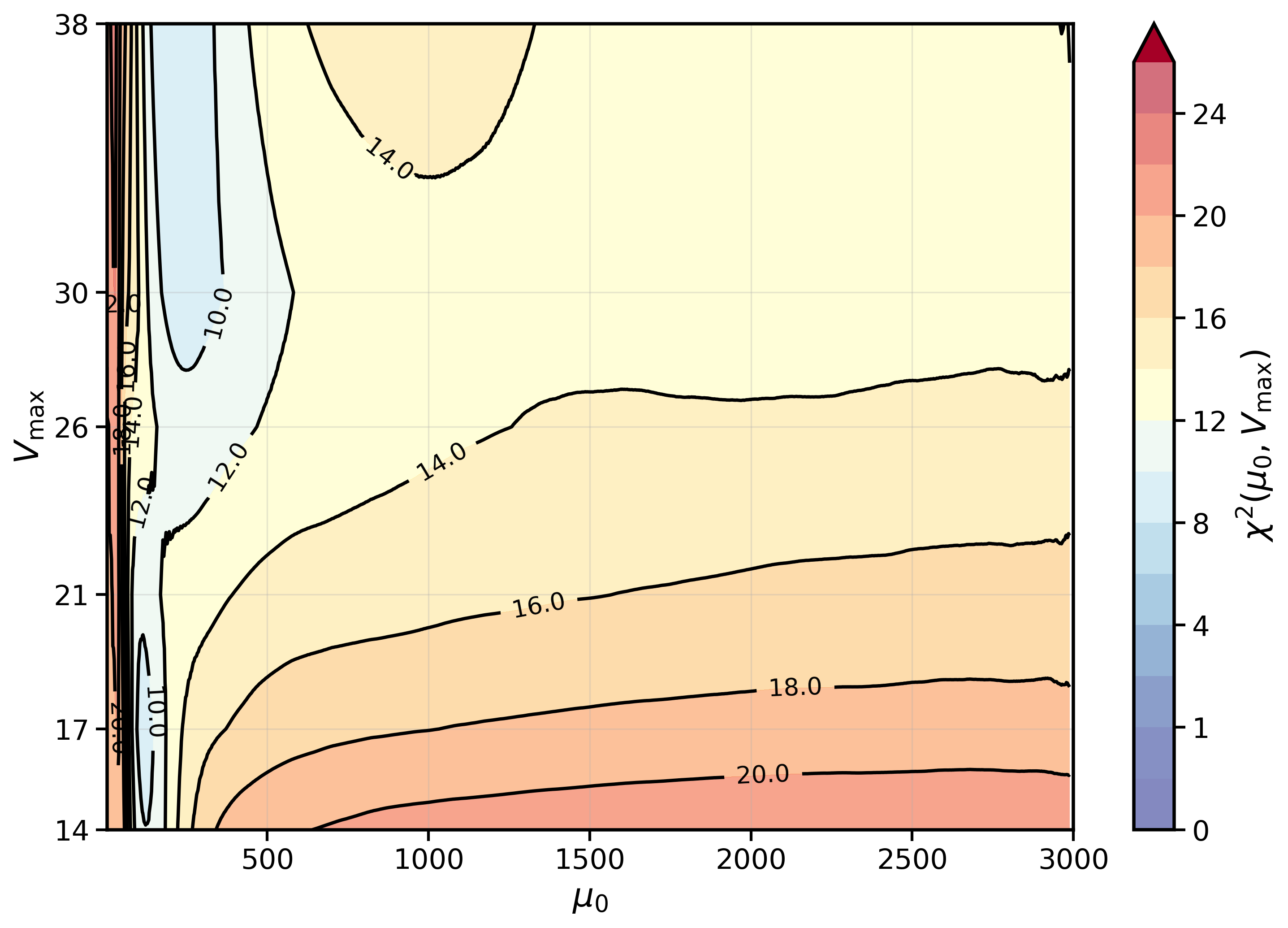}
\caption{Goodness of fit, $\chi^2(\mu_0,V_{\rm max})$, between the histogram of transient-image offsets from the critical curve and the offsets predicted by a model of a population of subhaloes of different concentrations. $\mu_0$ is the magnification of the transient images and $V_{\rm max}$ is the maximum circular velocity of the subhaloes, a proxy for concentration at fixed subhalo mass, here adopted as $\sim2.3 \times 10^8\,M_\odot$ (see text). }
\label{fig:chi2_vmax_contours_mu_h}
\end{figure}

\begin{figure}[h!]
\centering
\includegraphics[width=0.45\textwidth]{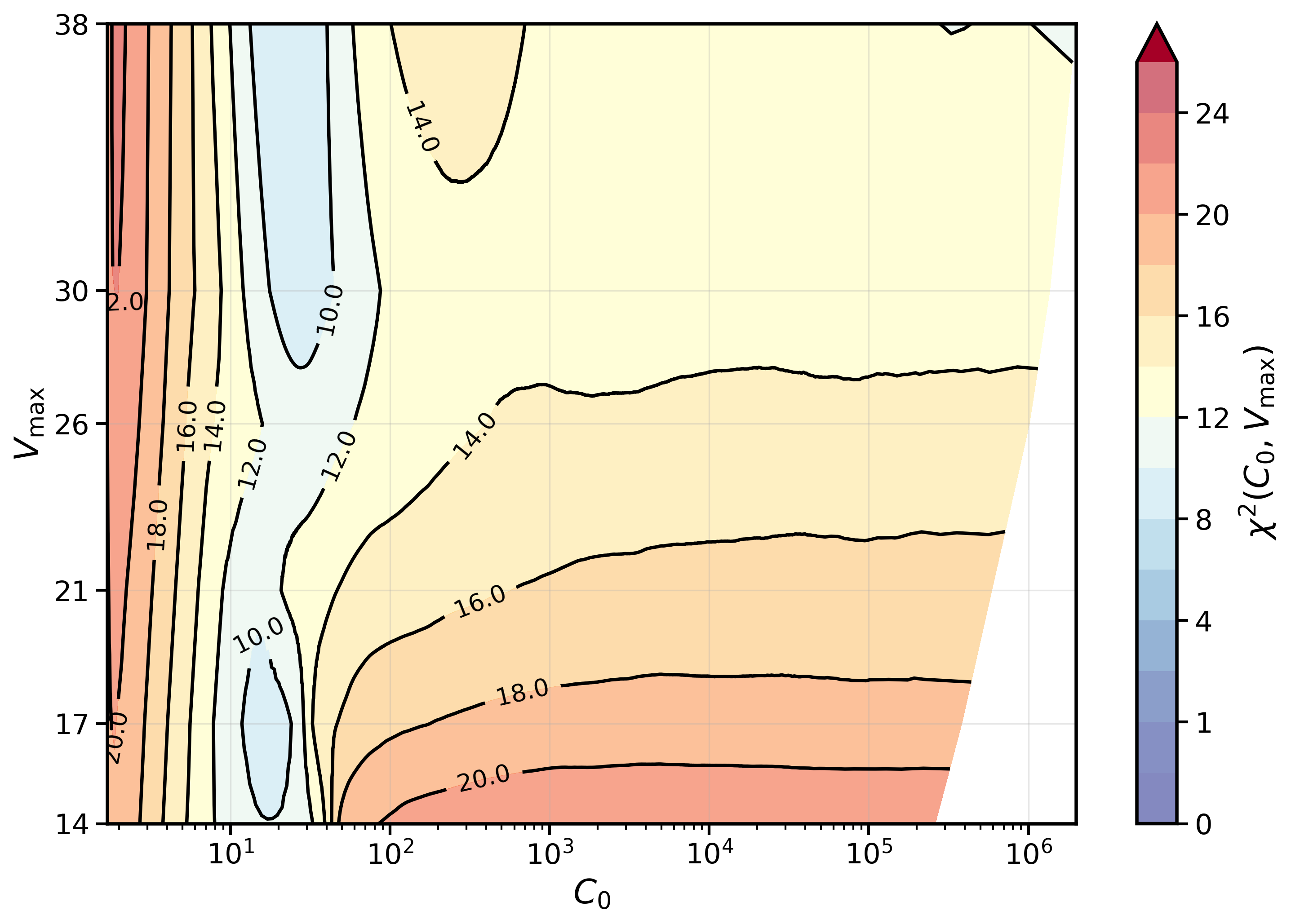}
\caption{Goodness of fit, $\chi^2(C_0,V_{max})$, between the histogram of transient-image offsets from the critical curve and the offsets predicted by a model of a population of subhaloes of different concentrations. $C_0$ is the total number of source stars of the lensed galaxy mapped into the region corresponding to one bin for $\mu_{macro}=100$ (detected  or not), and $V_{\rm max}$ is the maximum circular velocity of the subhaloes, a proxy for concentration at fixed subhalo mass, here adopted as $\sim2.3 \times 10^8\,M_\odot$ (see text). }
\label{fig:chi2_loglog_perfect_vmax_h}
\end{figure}

\begin{figure}[h!]
\centering
\includegraphics[width=0.45\textwidth]{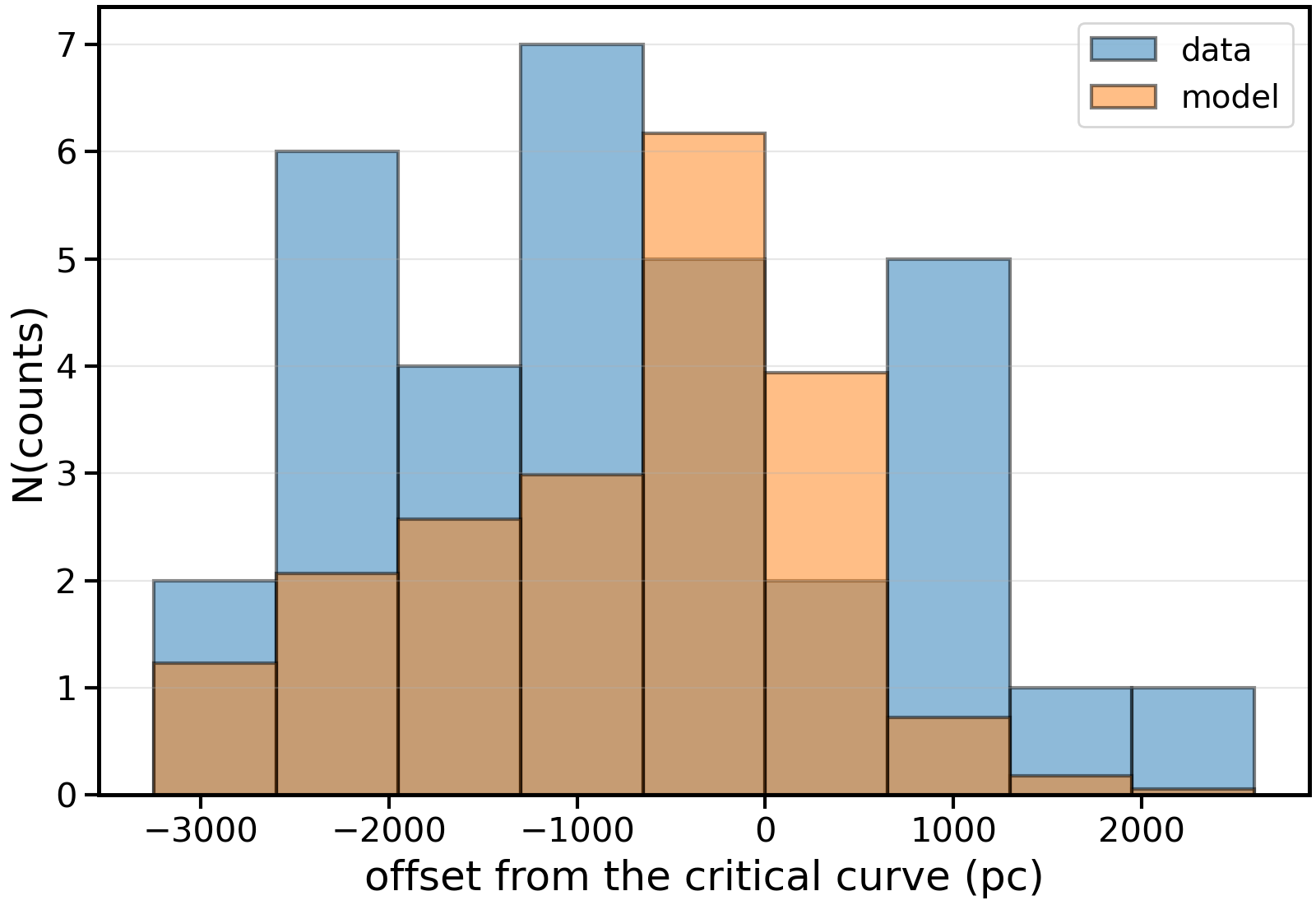}
\caption{Histogram of transient-image offsets from the critical curve and fit by a model of a population of subhaloes with $V_{max}=30\rm\, km\,s^{-1}$ and magnification $\mu_0\sim 1700$ (see text).}
\label{fig:mu_chi2_plot_025}
\end{figure}

%\FloatBarrier

\subsection{Fit to the full offset histogram. Case of a population of TNG subhaloes distributed according to their compactness weighted by their relative abundance: $\chi^2(\mu_0,\alpha)$ and $\chi^2(C_0,\alpha)$. \label{abundances}}

In this section we fit the histogram of offsets considering a population of TNG subhaloes distributed according to their compactness, related to $V_{max}$, $p(V_{max})$ (see Section \ref{sec:N_Q}). We take different values of the fraction of mass in subhaloes, $\alpha=0.04, 0.02,0.01,0.005,0.0025, 0.00125$. Thus, we repeat the calculations for a mix of suhbaloes with, $\alpha_{sh}(V_{max})=\alpha \ \langle p(V_{max})\rangle$, where $\langle p(V_{max})\rangle$ is the average of the $p(V_{max})$ corresponding to the different mass bins considered (see section \ref{sec:N_Q}) scaled to a $M_{sh}\sim 2.06 \times 10^8 M_\odot$ (we can consider other values of the mass $M'_{sh}$ shifting $V_{max}$ according to, $V_{max}'=V_{max}(M_{sh}'/2.06 \times 10^8 M_\odot)^{0.29}$).

\begin{figure}[h!]
\centering
\includegraphics[width=0.45\textwidth]{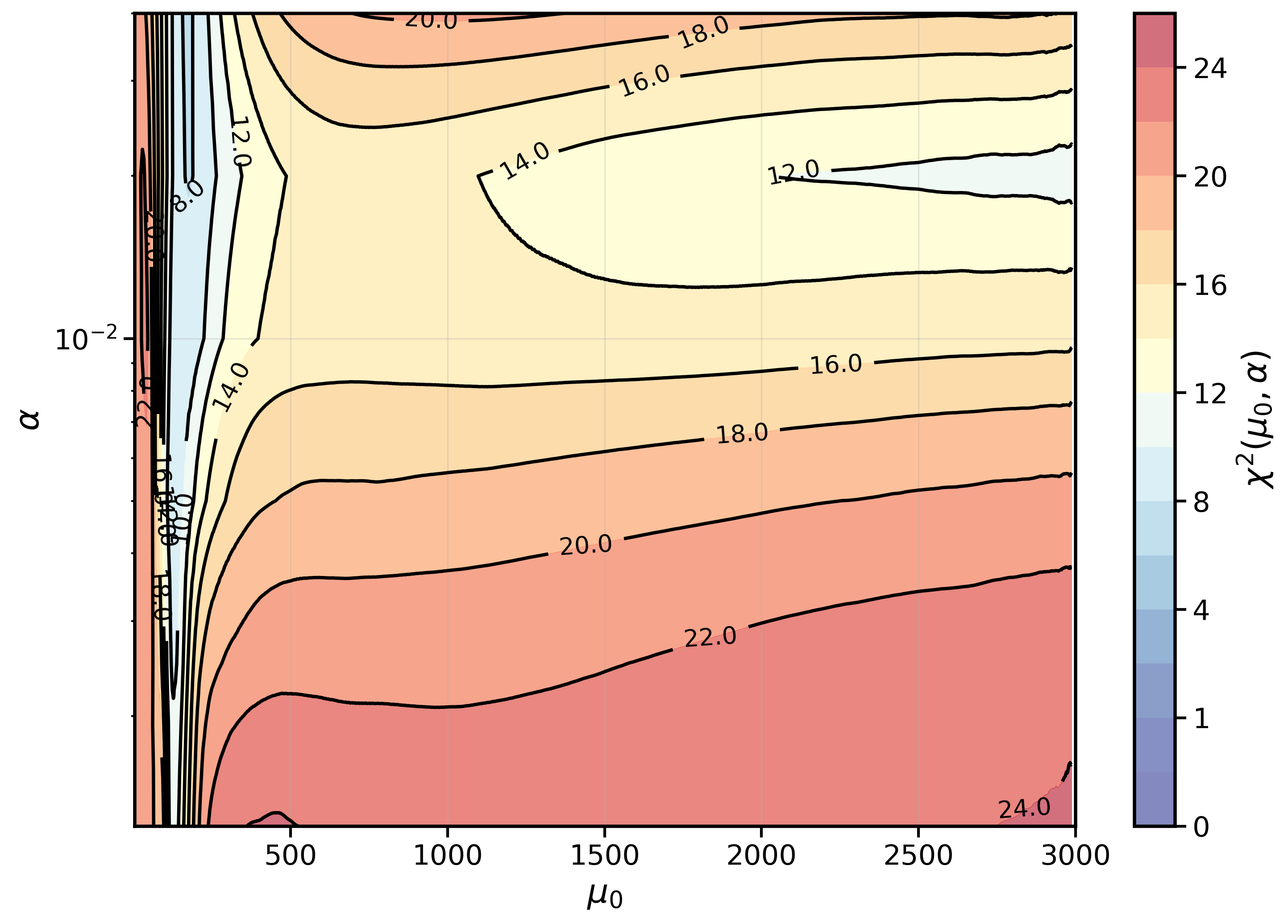}
\caption{Goodness of fit, $\chi^2(\mu_0,\alpha)$, between the histogram of transient-image offsets from the critical curve and the offsets predicted by a model of a population of subhaloes distributed according to their compactness. $\mu_0$ is the magnification of the transient images and $\alpha$ is the mass fraction in suhbaloes (see text). }
\label{fig:chi2_q_contours_mu_h}
\end{figure}

\begin{figure}[h!]
\centering
\includegraphics[width=0.45\textwidth]{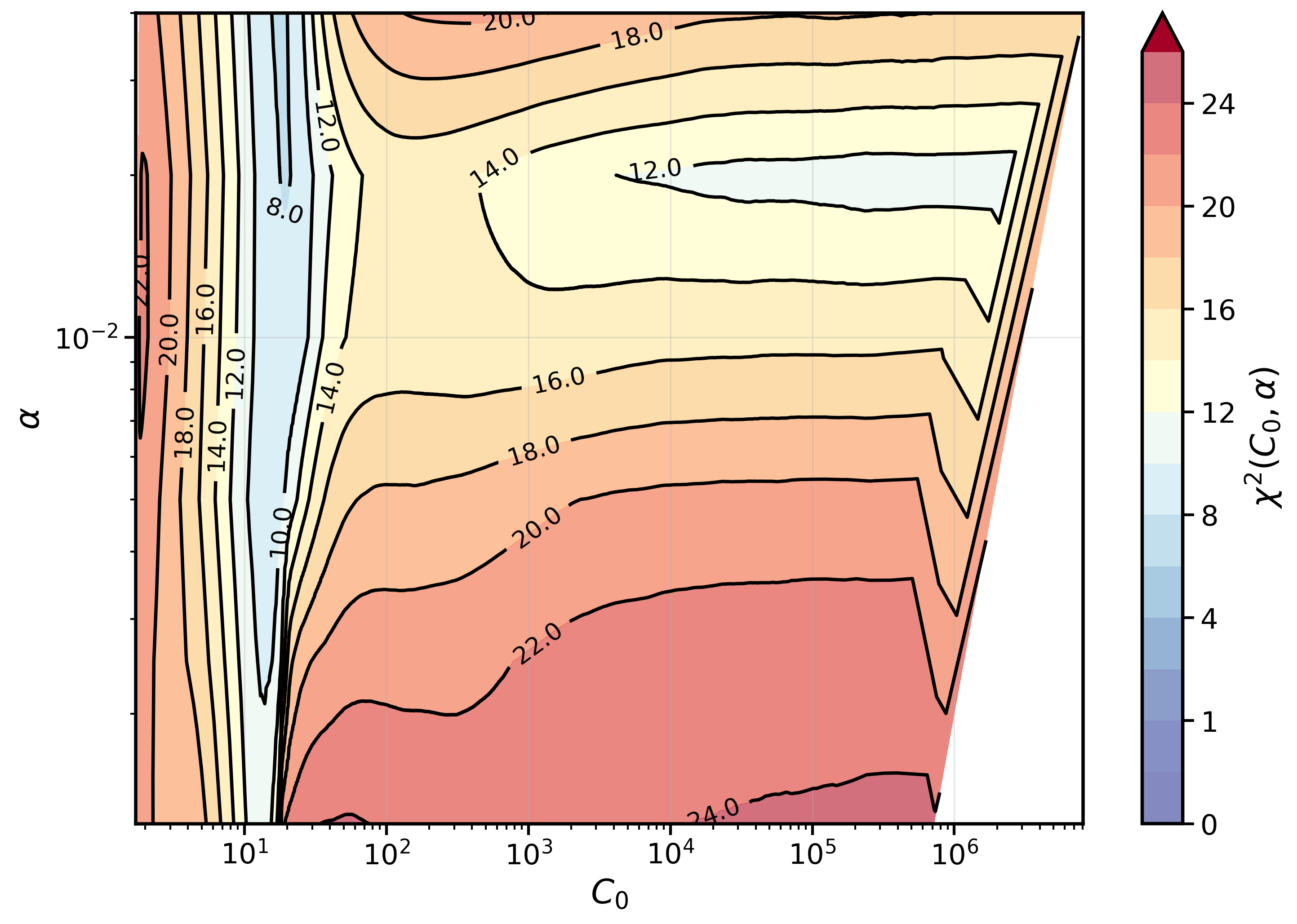}
\caption{Goodness of fit, $\chi^2(C_0,\alpha)$, between the histogram of transient-image offsets from the critical curve and the offsets predicted by a model of a population of subhaloes of different concentrations. $C_0$ is the total number of source stars of the lensed galaxy mapped into the region corresponding to one bin for $\mu_{macro}=100$ (detected  or not), and $\alpha$ is the mass fraction in suhbaloes (see text). }
\label{fig:chi2_q_contours_n0_h}
\end{figure}

\begin{figure}[h!]
\centering
\includegraphics[width=0.45\textwidth]{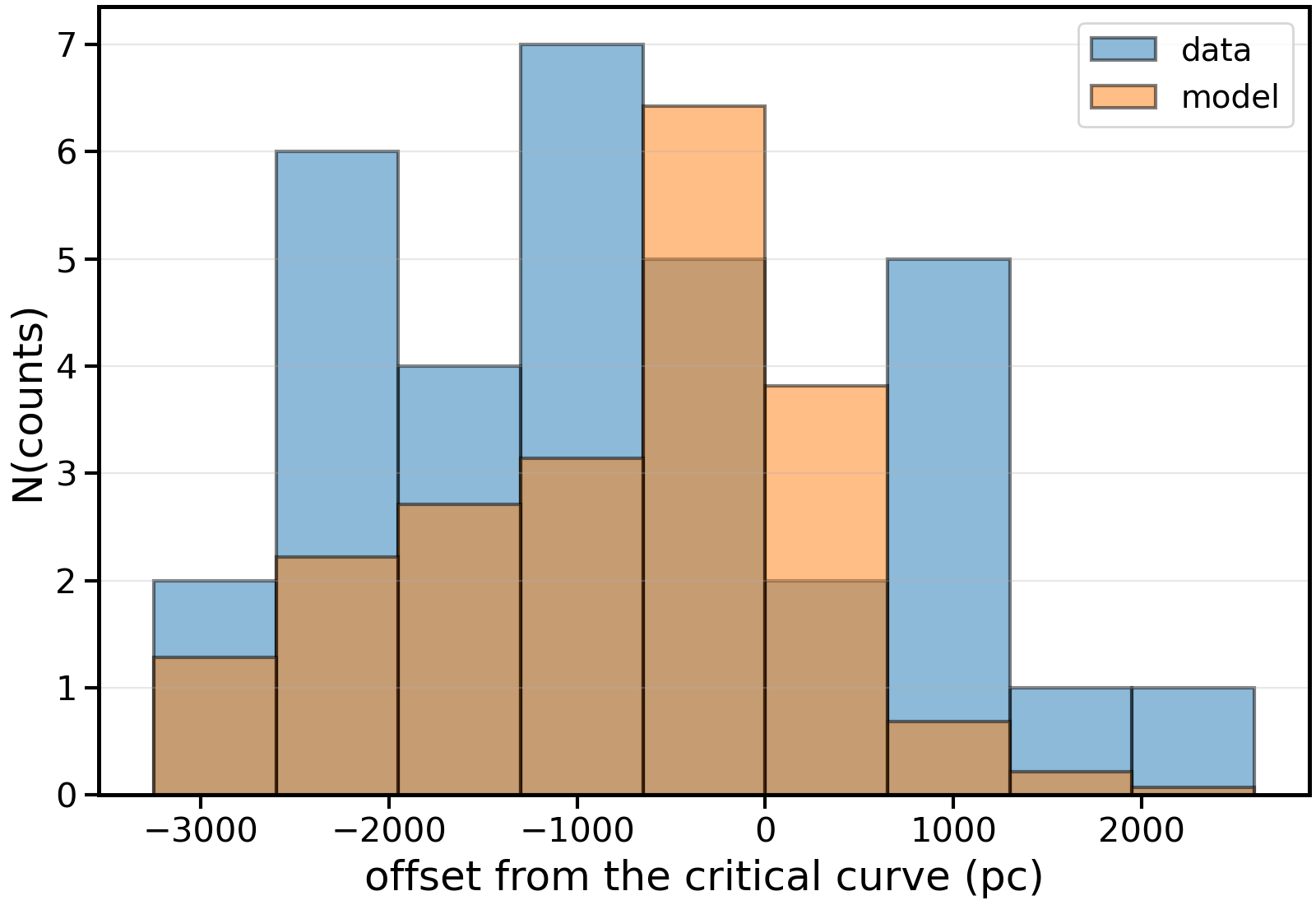}
\caption{Histogram of transient-image offsets from the critical curve and fit by a model of a population of subhaloes  
distributed according to their compactness  with mass fraction $\alpha=0.02$ and magnification $\mu_0= 1698$ (see text). }
\label{fig:mu_chi2_plot_q}
\end{figure}

In Figures \ref{fig:chi2_q_contours_mu_h} and \ref{fig:chi2_q_contours_n0_h}  we show $\chi^2(\mu_0,\alpha)$ and $\chi^2(C_0,\alpha)$, which are very similar to Figures \ref{fig:chi2_contour_mu_histo} and \ref{fig:chi2_loglog_perfect_histo} corresponding to the point mass case. As in this case, the relative minimum of interest, $\chi^2_{min}\lesssim12$,  corresponds to  $\alpha\sim0.02$, with confidence interval $0.01\lesssim\alpha\lesssim 0.03$ at 68\% C.L. ($0.007\lesssim\alpha\lesssim 0.038$ at 90\% C.L.). In Figure \ref{fig:mu_chi2_plot_q} we present a representative good fit for $\alpha=0.02$ and $\mu_0=1698$ (see Model 3 in Table \ref{tab:resultados}).

\section{Discussion}

\subsection{Mixed population of stars and subhaloes}

{The simultaneous action of subhaloes and stars appears as the most natural possibility to describe gravitational lensing close to the critical curve. In principle, the mass spectrum of a mix of  compact deflectors may be irrelevant to determine the PDF of magnifications if, as in the case under study, the size of the source approximates the point-like limit (i.e. it is very small compared with the size of the Einstein radius of the less massive deflector in the mix). However, as discussed in Sect.~\ref{sec:PDFpop} (see also the Appendix \ref{sec:mixed}), simulating stars and subhaloes together is demanding because their Einstein radii differ greatly: a single magnification map would need to be both very large and very finely sampled. We therefore average the magnification PDFs of many independent realizations of the mixed population, each computed over a region adapted to the stellar scale (see Appendix \ref{sec:mixed}).
Since each $PDF(\mu)$ requires many realizations, repeating the calculations of the previous sections (which vary the fraction of mass in micro- and millilenses and the compactness of the subhaloes) for the mixed population would be computationally very expensive. Instead, we focus on the parameter most relevant to the mixing, the ratio between the mass fractions in stars and in subhaloes, keeping the total fraction of mass in both fixed at a reference value of 1\%. We consider, as the most interesting case to study the impact of the mixing, subhaloes with the highest compactness as the contribution from the subhaloes will progressively dissolve in the smooth matter distribution when their compactness diminishes and, hence, becoming the mix a single population of stars. We compute PDFs for mixed populations of $1\,M_\odot$ stars contributing to the total mass with fractions  $\alpha_*= 0.01,0.0075, 0.005,0.0025,0.00125$, and $10^8\,M_\odot$ subhaloes contributing with $\alpha_{sh}=0.01-\alpha_*$. 

\begin{figure}[h!]
\centering
\includegraphics[width=0.45\textwidth]{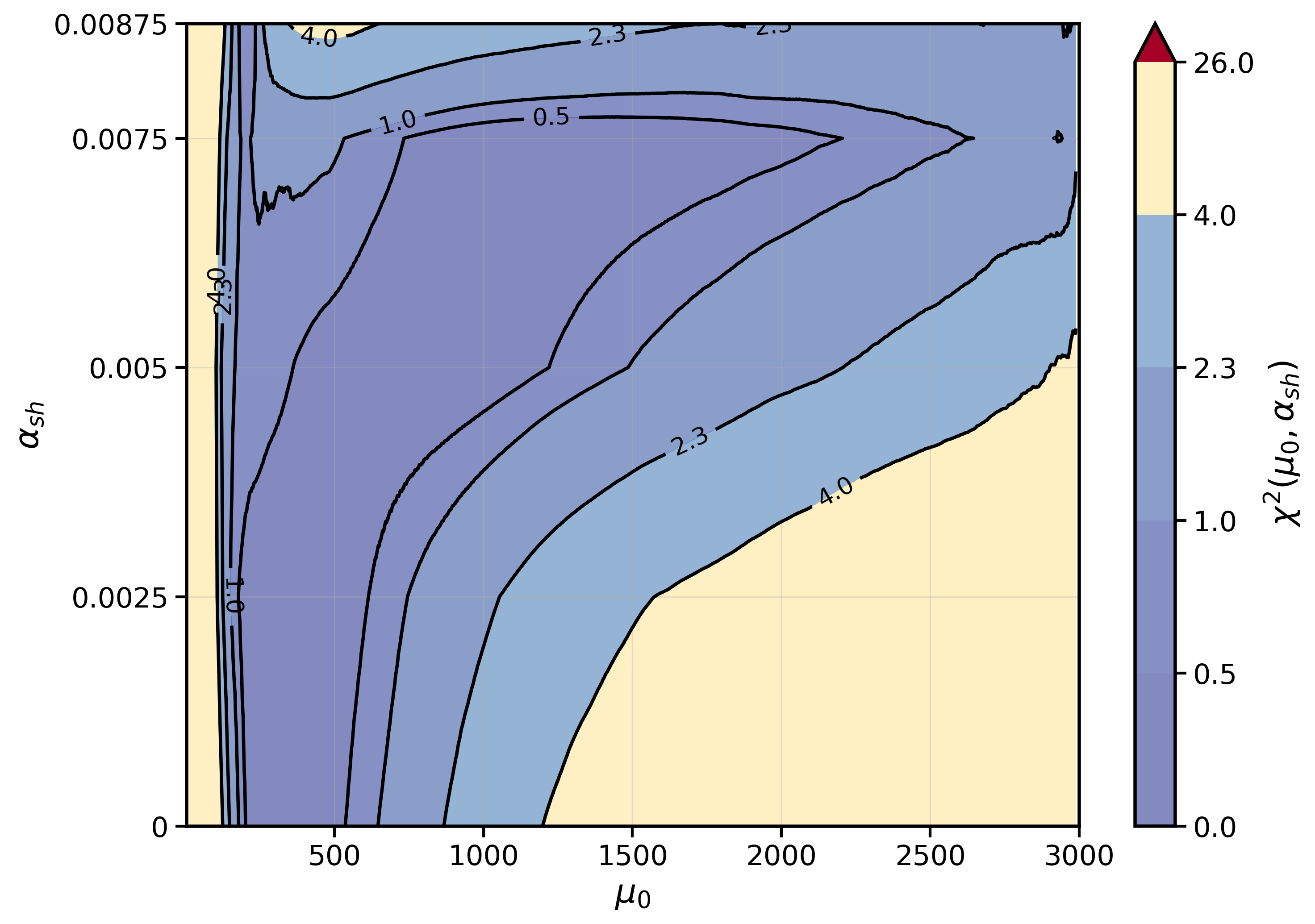}
\caption{Goodness of fit, $\chi^2(\mu_0,\alpha_{sh})$, between the observed numbers of transient images inside and outside the critical curve and those predicted by a model of a mixed population of point-mass microlenses and subhaloes. $\mu_0$ is the magnification of the transient images and $\alpha_{sh}$ is the mass fraction in subhaloes ($\alpha_*=0.01-\alpha_{sh}$ is the fraction of mass in stars, see text).}
\label{fig:contour_2_mu}
\end{figure}

\begin{figure}[h!]
\centering
\includegraphics[width=0.45\textwidth]{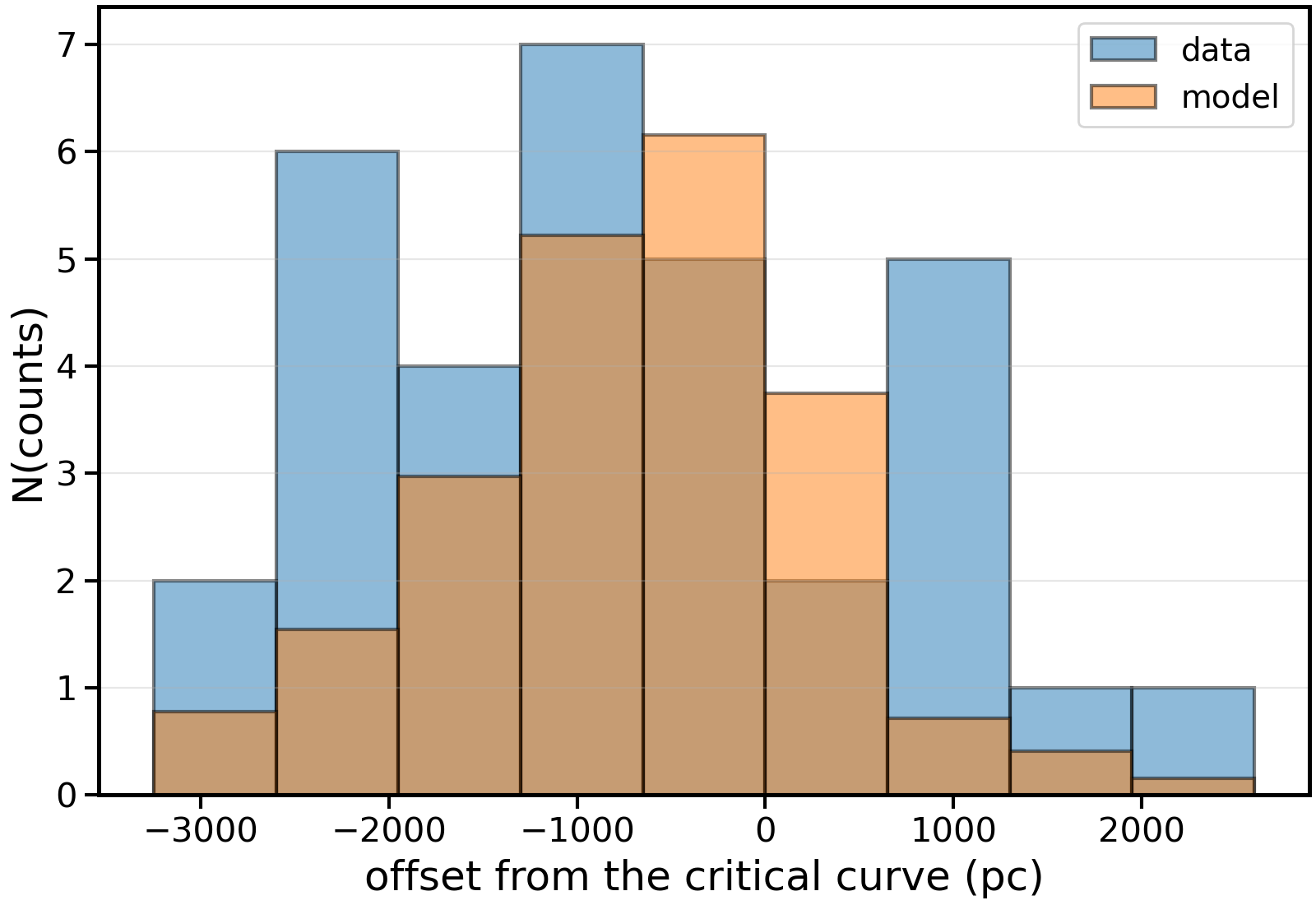}
\caption{Histogram of transient-image offsets from the critical curve and fit by a model of a maximally mixed population (50\% in stars, 50\% in subhaloes) with  $\alpha_*=0.01$ and $\alpha_{sh}=0.01$.}
\label{fig:mu_chi2_plot_2}
\end{figure}

We have used these PDFs to fit the experimental 24:9 skewness between inside and outside, with respect to the critical curve, images. In Figure \ref{fig:contour_2_mu} we plot the resulting $\chi^2(\mu_0, \alpha_{sh})$, which can be compared with the cases of only stars (Figure \ref{fig:contour_mu}) and only subhaloes (Figure \ref{fig:vmaxcontour_mu}). Notice that, in Figure \ref{fig:contour_2_mu}, an exact matching is possible for all the range of relative mass fractions, $\alpha_{*}$ and $\alpha_{sh}=0.01-\alpha_{*}$, and that the region corresponding to the 68\% confidence interval ($\chi^2=\chi_{min}^2+2.30$) includes a wide range in magnification. 

As an exploratory test, we examine whether a maximally mixed population (50\% in stars, 50\% in subhaloes), with $\alpha_*=\alpha_{\rm sh}=0.01$, can also fit the transient-image offset histogram. The results (see Figure \ref{fig:mu_chi2_plot_2} and Model 4 in Table \ref{tab:resultados}) show that the global features of the histogram, namely its width and asymmetry, are reasonably well reproduced, particularly considering that this is not a best fit over any parameter (such as $\alpha_{\rm sh}$ or $\alpha_*$) but a single trial with (suitable) chosen values.

Thus, it can be concluded that a mixed population of stars and subhaloes can also  account for the global features of the distribution of transient images around the critical curve of the Dragon Arc.

\subsection{Goodness of fit \label{sec:good}} 

\begin{table}[htbp]
  \centering
  \caption{Parameters of the observed and fitted histograms}
  \label{tab:resultados}
  \begin{tabular}{lccc}
    \hline
    Model & Centroid & FWHM & $\chi^2/\nu$ \\
     & (pc) & (pc) & \\
    \hline
    Data & $-758.3\pm234.2$ & $3161.2\pm395.2$ & ---\\
    Model 1 & $-785.1\pm185.6$ & $2505.6\pm 313.2$ & 1.77 \\
    Model 2&  $-710.3\pm184.9$  & $2496.4\pm 312.1$  & 1.87 \\
    Model 3&  $-775.2\pm183.7$  & $2479.5\pm 305.2$  & 1.78 \\
    Model 4 &  $-680.3\pm171.3$  & $2312.4\pm 284.6$  & 1.61 \\
    \hline
  \end{tabular}
  \vskip 0.25 truecm
  \par\footnotesize Data: values corresponding to the observed histogram of transient-image offsets, from \cite{2025ApJ...978L...5B}.
Model 1: stars alone with stellar fraction of mass, $\alpha_*$, variable; best-fit for $\alpha_* = 0.02$.
Model 2: subhaloes alone, with $\alpha_{\rm sh} = 0.02$ fixed and compactness proxy, $V_{\rm max}$, variable; best-fit for $V_{\rm max} = 30 \rm\,km\,s^{-1}$.
Model 3: subhaloes mix with relative abundances set from the compactness distribution, $p(V_{max})$, and total subhaloes mass fraction, $\alpha_{sh}$, variable; best-fit subhalo mass fraction $\alpha_{\rm sh} = 0.02$.
Model 4: maximally mixed population of stars and subhaloes, with $\alpha_* = \alpha_{\rm sh} = 0.01$ fixed.
\end{table}

{The best fits to the offset histogram (see Table \ref{tab:resultados}) correspond to $\chi^2/\nu$ in the 1.61 to 1.87 range, comparable to the $\chi^2/\nu=1.8$ best fit value obtained by \cite{2025ApJ...978L...5B} for the  $\psi$DM model with a de Broglie scale of 10 pc. Hence, CDM-TNG numerical subhaloes can reproduce the transient-image distribution as well as $\psi$DM.

As several bins are sparsely populated ($N<5$), we have also tried the statistics of \cite{1979ApJ...228..939C} and  \cite{mighell1999}, obtaining basically the same global offset and width for the model (although without improving the goodness of fit). Taking into account this and other issues like the idealization of the critical curve or the non-considered impact of other errors than Poissonian noise, the hypothesis that with a more realistic description of the critical curve and of the uncertainties, point-masses and TNG subhaloes can fit the observations with $\chi^2/\nu\sim 1$ seems reasonable. Specifically, the largest departures from the fit at large offsets may be explained by the fact that in some regions where transients appear (region labeled A in Figure 1 of \citealp{2025ApJ...978L...5B}, for instance) the magnification gradients are less steep and images at large distances from the critical curve can also experience high magnifications. The irregular interplay between the critical curve and the lensed galaxy at the intersections may also contribute to the departures from the model. 

These considerations do not substantially affect the key results: once the anchoring of the magnification contours around the critical curve at $\mu_{\rm macro}=\pm100$ by \cite{2025ApJ...978L...5B} is accepted, the adoption of the linear approximation, or of any other reasonably smooth function describing the magnification profile near the critical curve, has a limited impact on the modeled width and skewness of the distribution of transient images.

Consequently, the hypothesis studied in this work, that the global shape of the histogram of offsets, and in particular its width, can be explained by micro- and/or milli-lensing induced by a population of sufficiently compact objects (stars, TNG-CDM subhaloes, or both), is supported by our results.}

\subsection{Variability scales for stars and subhaloes} 

When a caustic crossing can be approximated by a straight-fold caustic crossing, flux variability induced by the relative movement between source and caustic mainly depends on the size of the source, reaching the maximum magnification at a distance from the nominal position of the caustic of around 0.65 times the radius of the source (considered as an uniform disk) and half-maximum brightness around 2.15 times the radius of the source. Fits to light curves across caustics in  magnification maps corresponding to images close to the critical curve in the Dragon Arc, show that in the case of stars the fold-caustic approximation works very well and the variability from the peak to half-brightness can take several days, adopting a relative velocity between caustic and source of $1000\rm\, km\ s^{-1}$ (\citealp{2025ApJ...978L...5B}). However, the idea of a sharp decrease of the flux to a few percents of the maximum is not always what the magnification maps or the straight-fold caustic approximation predict; for caustic crossing from outside to inside, the brightness may reach a minimum 30\% of the peak intensity and then  experiment an enhancement depending on the complexity of the magnification map features. In fact, inspection of several magnification maps reveals a variety of events beyond single caustic crossing, including double caustic crossing, which spans a range of distances between the two caustics. Thus, the possibility of non-transient lensed images cannot be automatically discarded, even in a scenario of microlensing by a population of stars alone.

In the case of the subhaloes, a magnification map matching the spatial resolution of the source and the high macro-magnifications close to the critical curve is computationally very expensive for it would imply, even with the highly efficient IPM technique, shooting $\mu_{macro}N_{pix}\times N_{pix}$ rays, with $N_{pix}=l/R_*$, where $l$ is the map size. Taking into account that the Einstein radius of 1$M_\odot$ spans 13.3 light-days at the lensed galaxy plane  and taking $R_*=0.03$ light-days, a map of subhaloes of mass $M_{sh}$ of $l=1$ Einstein radius would imply $N_{pix}=4.4\times 10^2\sqrt{M_{sh}/M_\odot}$. Thus, for $M_{sh}\gtrsim 10^6M_\odot$, such a map would imply a computational effort out of the scope of the present work. 

To, at least, explore the impact of the numerical mass profiles of the subhaloes in the caustic shape we generate some maps of reduced size for smaller masses.  Our results indicate that the straight-fold caustic crossing can still be representative of part of the events associated to the more compact subhaloes, although the changes in the slope of the mass density profile can enhance the richness of features in the light-curves departing from the straight-fold caustic approximation. An statistical study of light-curves along different random tracks on magnification maps is needed to study the probabilities of transient and non-transient images in both cases, stars and subhaloes. We defer this study for future work.

\subsection{Image splitting probability in the sparse case}

{As studied in the case of lensed quasars by \cite{2025ApJ...984..145M}, when a subhalo is aligned with an image, this image can be split in subimages and if the subhalo is close to the critical curve, i.e. affected by a high macro-magnification, the separation may allow detection with HST or JWST. According to Eq. 11 of \cite{2025ApJ...984..145M}, the separation between the subimages is given by 

\begin{equation}
\label{eq:deltax}
  \Delta x=2\times 1.9\times 10^{-6}\sqrt{\mu_{macro}}\sqrt{M_{encl}/M_\odot}\rm\, arcsecond,  
\end{equation}
where $M_{encl}$ is the subhalo mass enclosed by the subimages and $1.9\times 10^{-6}\rm\, arcsecond$, is the Einstein radius of a solar mass point microlens at Abell 370 cluster. Then, the separation between subimages depends not only on the mass of the subhaloes but also on the compactness through lensing efficiency (i.e. $M_{encl}/M_{sh}$). To explore the possibility of detecting splitting of the images located at different offsets from the critical curve (and, hence, with different $\mu_{macro}$), we adopt a limiting resolution for the JWST of $0.05\rm\, arcsecond$. In this case, according to Eq. \ref{eq:deltax}, it would be possible to detect the splitting induced by subhaloes of masses above $M_{sh}\gtrsim 5\times 10^6 M_\odot$ in all the transient images, although for the ones with the larger offset with respect to the critical curve (i.e. the ones with the smaller $\mu_{macro}$), we may detect only 70\% of the subhaloes (those with the larger compactness) while for images close to the critical curve we may detect 95\%. If we want to include $M_{sh} = 10^6 M_\odot$ in the range of subhalo masses, then the detection of splitting would be limited to images with offsets $\lesssim 0.125\rm\,arcseconds$ with respect to the critical curve.

Estimating the probability of detecting the splitting of a transient image would require computing the optical depth, $\tau_{\rm eff}=(A_c/\pi)\,\kappa\,\mu_{\rm macro}\,\alpha_{sh}$, where $\alpha_{sh}$ is the mass fraction in subhaloes and $A_c$ is the area enclosed by the subhalo caustic. Sources within this region are likely to be mapped into at least two images of comparable brightness \citep{2025ApJ...984..145M}. This would in turn require evaluating $A_c$ for subhaloes of different compactness, together with the corresponding probability of a detectable splitting. However, such a calculation is unnecessary here: the previous results show that detecting a transient requires very high magnifications, $\mu\sim1000$, which subhaloes can provide only close to the inner border of a caustic. Hence, for a population of subhaloes alone, all transient images are expected to be split into subimages, resolvable for $M_{\rm sh}\gtrsim5\times10^6\,M_\odot$.

However, the likely presence of stellar microlenses drastically changes this conclusion. Each branch of the bifurcated beam can undergo strong, uncorrelated magnification changes induced by the small-scale granularity of the stellar mass distribution.

 As we have commented in the previous section, the main statistical properties of magnification are maintained for a mixed population of subhaloes and stars. Consequently, as far as a very high magnification, i.e. a low probability, is associated to detection, the probability of both sub-images\footnote{Lying in uncorrelated regions of the magnification pattern, locally ruled by the stars.} being simultaneously observed is very unlikely if a significant fraction of stars is present in the deflectors population.

\section{Conclusions}

The main conclusion of this work is that numerical TNG subhaloes, stars, or a mixed population of both, with abundances within the mass-fraction range predicted by the TNG-CDM simulations, can account for the asymmetry and width of the distribution of transient-image offsets relative to the critical curve observed in the Dragon Arc. This indicates that CDM-based cosmology is consistent with the observations. The results are described in more detail below.

{

1. We find that the distribution $p(q)$ of the compactness proxy, $q=V_{\rm max}^3/M_{\rm sh}$, for CDM subhaloes in the TNG simulation is approximately independent of subhalo mass over $10^8$–$10^{12}\,M_\odot$. For a representative macro-magnification close to the critical curve, $\mu_{\rm macro}=120$, the inferred $p(q)$ implies that 48\% of subhaloes have a lensing efficiency above 84\% and 21\% reach 99\% (the point-mass limit). These efficiencies are much higher than those of NFW profiles with typical concentrations ($c_{\rm NFW}=30$, \citealp{2025ApJ...978L...5B}), for which the efficiency is $\lesssim17$\% at $M_{\rm sh}=10^8\,M_\odot$ and $\lesssim0.2$\% at $M_{\rm sh}=10^6\,M_\odot$. This may explain why NFW-based models struggle to predict transients away from the critical curve. Highly truncated NFW profiles may alleviate this lack of lensing efficiency.

2. Numerical TNG cosmological subhaloes that span a wide range of compactness values, $q$, can reproduce the observed 24:9 skewness between transient images lensed inside and outside the critical curve as well as stars (or point-mass microlenses in general). We show that this result extends to a mixed population of stars and subhaloes. 

3. We fit the distribution of transient-image offsets relative to the critical curve, with different populations of micro- and/or milli-lenses (stars alone, subhaloes alone or a mix of both), reproducing the global asymmetry and width of the distribution (see Table \ref{tab:resultados}).

4. To perform these fits we consider fractions of mass in stars and/or subhaloes ($0.001\lesssim\alpha\lesssim0.04$) within the range predicted by the TNG-CDM simulations. Both a stellar microlens population and a subhalo millilens population are compatible with $\alpha\sim0.02$, with $\alpha\gtrsim0.01$ for stars and $0.01\lesssim\alpha\lesssim0.03$ for subhaloes at 68\% C.L. The 68\% C.L. region typically corresponds to magnifications between $\sim500$ and $\sim2000$, and source plane densities, between $\sim 8\times10^{-5}\,\rm pc^{-2}$ and $\sim 8\times10^{-3}\,\rm pc^{-2}$. These values may be compatible with micro-lensing of a population of RGB and AGB stars in the lensed galaxy with $-8<M<-6$.

}
\FloatBarrier

\begin{acknowledgments}
E.M. acknowledges support from grant PID2025-160091NB-C31, financed by the Spanish Ministerio de Ciencia, Innovación y Universidades/Agencia Estatal de Investigación.

LT and JMC acknowledge the support by the European Research Area (ERA) via the UNDARK project (project number 101159929) and the MICINN through the grant ``DarkMaps'' PID2022-142142NB-I00.
\end{acknowledgments}

\appendix

\section{Methods to compute PDFs \label{app:twomethods}}

In the first two subsections of this appendix we cross-check the method used to obtain high S/N microlensing PDFs (see section \ref{sec:PDF}) with the standard procedure. In the third subsection we give the details of the PDF calculations for different regions close to the critical curve.

\subsection{Direct (large scale) approach: population of subhaloes distributed around the critical curve under the action of the cluster gravitational field}

The standard method consists in mapping back to the source plane a region enclosing the critical curve under the simultaneous action of the gravitational field of the cluster and of the subhaloes population to compute a magnification map. Problems of this method are: low spatial resolution and/or relatively poor statistics (as we need to sample large regions to have a minimum  number of massive subhaloes), and, at difference with the typical cases of micro- or milli-lensing, it is needed to calculate magnifications not for sources but for images (i.e. it is needed to deal with multiplicity). In principle, in the fold caustic approximation the multiplicity is manifested by pairs of images one at each side of the critical curve. Then, for a small region around the critical curve it is enough to map, independently, the outside and inside regions to the critical curve. However, as our interest here is just to cross-check Equation \ref{eq:M}, we are going to adopt a simpler approach considering the Singular Isothermal Sphere (SIS) approximation, in which there are one-to-one maps between each of the halves of the image plane ($x_2 > 0$ and $x_2 < 0$ regions) and the source plane. Thus, if we compute the magnification map of a small region around the critical curve for $x_2 > 0$ (see bottom left panel in Figure \ref{fig:hemispheric}) we will obtain a pattern showing two cones (top left panel in Figure \ref{fig:hemispheric}), one of them corresponding to the points outside the critical curve (positive parity, PP, images, top middle panel in Figure \ref{fig:hemispheric}) and the other to the points inside the critical curve (negative parity, NP, images, top right panel in Figure \ref{fig:hemispheric}). Then, using these "hemispheric" magnification maps we can easily derive the PDFs for NP and  PP images (see Figure \ref{fig:hemispheric}).  To obtain the magnification map, we have considered at the image plane a rectangular region of $\pm2$ arcseconds above and below the critical curve extending $\pm8$ arcseconds in the perpendicular direction. We have distributed subhaloes of $6\times 10^6M_\odot$ with a projected mass density $\kappa_*=0.05$ in a circle enclosing the rectangle at the image plane. (As this is not going to affect the test, for simplicity, we take point-mass subhaloes). Then, using the Inverse Polygon Mapping technique \citep{2006ApJ...653..942M,2011ApJ...741...42M}, we map the rectangle onto the source plane obtaining the magnification map of bi-conical aspect represented on the upper left panel of Figure \ref{fig:hemispheric}. If now, we transport the magnification map to the image plane we obtain the map shown in the bottom left panel, which, although it is not properly a "magnification map at the image plane", traces the patchy critical curve and other regions of high magnification under the combined action of the central cluster and the subhaloes. Then, we crop the bi-conical magnification map in two cones (more adequately, circular sectors) of radius restricted to $\mu_{macro}\leq 100$ (see Figure \ref{fig:hemispheric}). From each map we obtain the PDF which is going to be compared with the corresponding PDF inferred from the method we want to test (see next section).

\begin{figure*}[h!]
\centering
\includegraphics[width=0.9\textwidth]{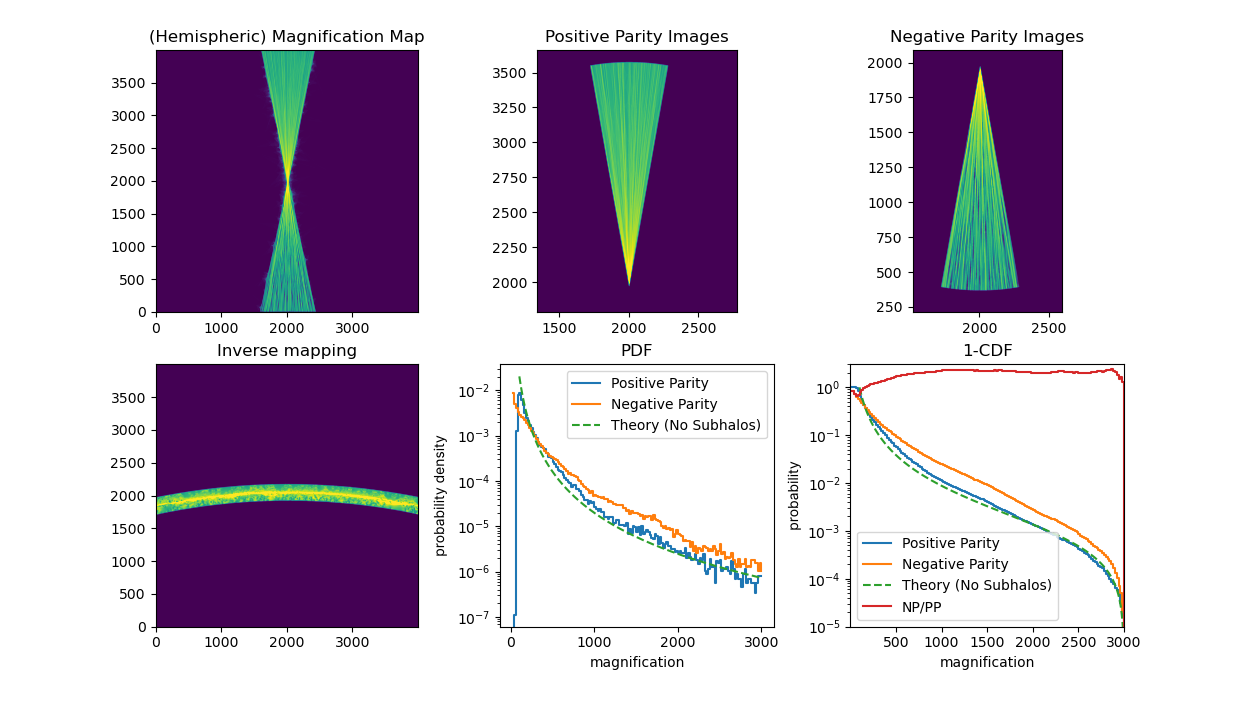}
\caption{Large scale magnification maps and PDFs. The inverse mapping panel corresponds to the image plane and traces the critical curve and the high magnification region around that is mapped onto the magnification map. Axis values in the map panels are in pixel units.}
\label{fig:hemispheric}
\end{figure*}

\subsection{Small scale approach: combination of local PDFs from the subhaloes calculated at different distances from the critical curve weighted with the global PDF induced by the cluster gravitational field}

Let $p_{sh}^{(\kappa,\gamma)}(\mu)$ be the probability that an image at a location $(x_1,x_2)$ with convergence and shear, $\kappa(x_1,x_2)$, $\gamma(x_1,x_2)$, induced by the cluster gravitational field experiments magnification $\mu$ as an effect of the granulation of part of the mass in compact objects (subhaloes in our case). Let $p_{cl}(\kappa,\gamma)$ the probability that the local linear distortion induced by the gravitational action of the cluster at a given point is  $(\kappa,\gamma)$. Then the global probability of $\mu$ is given by, $p(\mu)\propto p_{sh}^{(\kappa,\gamma)}(\mu)p_{cl}(\kappa,\gamma)$. When a bijection $\mu_{cl} \rightleftarrows(\kappa,\gamma)$ exists\footnote{In our case we adopt for the shear at the critical curve $\gamma_c\sim 0.5$, which implies $\kappa-\gamma=0$ close to the critical curve.}, we can simply write: $p(\mu)\propto p_{sh}^{\bar \mu}(\mu)p_{cl}(\bar \mu)$, where $\bar\mu$ is the macro-magnification induced by the cluster. With this approach, we avoid the problems of low spatial resolution and poor statistics. 

To cross-check the validity of the two approaches, we compute with the small scale approach PDFs with $\kappa_*=0.01\kappa=0.0495$ (PP case) and $\kappa_*=0.01\kappa=0.0505$ (NP case) with macro-magnifications in the $\mu_{macro}=100$ to 1000 range, which correspond to the region considered to obtain the PDFs from the large scale magnification maps. For each case, we compute 100 maps, obtain the corresponding 100 PDFs and average them weighted with the global probability induced by the cluster (see Eq. \ref{eq:M}). The results are shown in Figure \ref{fig:pdftest}. The agreement within the noise is remarkable and supports the method used to obtain high S/N PDFs. 

\begin{figure*}[h!]
\centering
\includegraphics[width=0.9\textwidth]{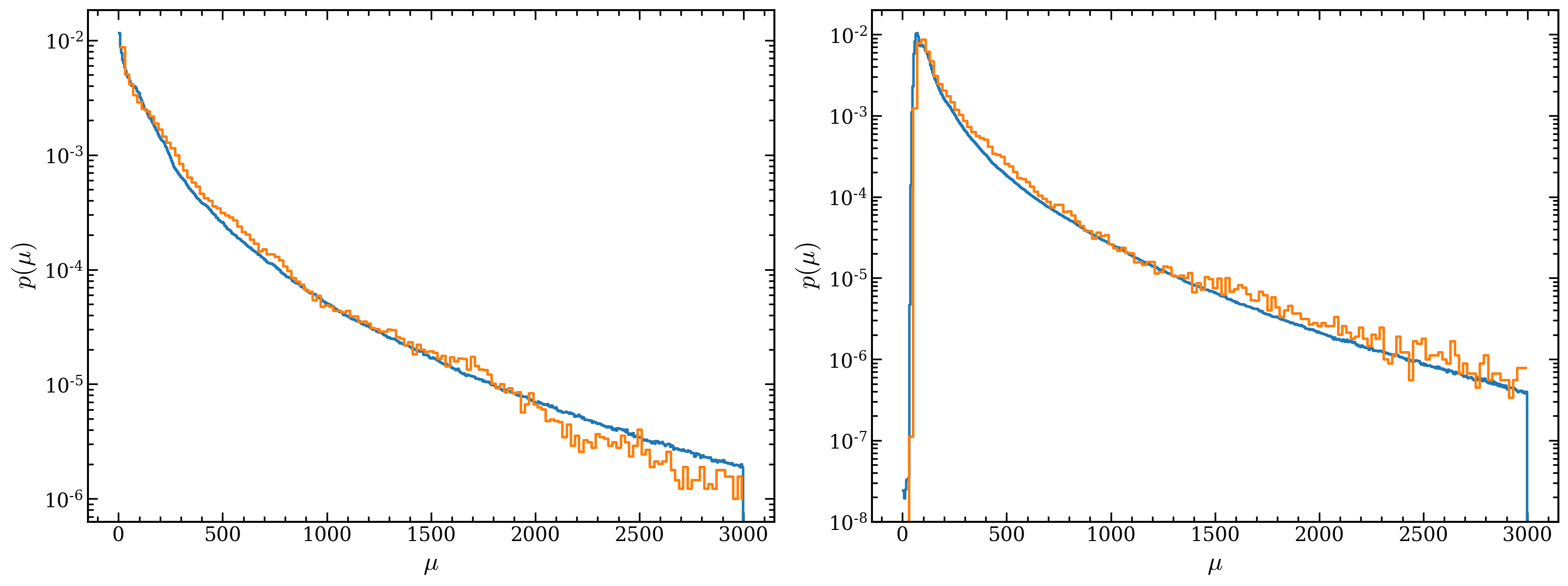}
\caption{Comparison between the PDFs obtained with two different methods. Blue lines: obtained from local PDFs of the subhaloes weighted with the PDF of the cluster. Orange  lines: obtained considering simultaneously the cluster and the subhalo distribution. Left (right) panel: negative (positive) parity.}
\label{fig:pdftest}
\end{figure*}

\subsection{PDF calculation for a region/bin close to the critical curve}
\subsubsection{Stars or subhaloes alone \label{sec:alone}}

 According to Eq. \ref{eq:stats} we need to compute $p_i(\mu)$ for the different regions/bins. Each region is a  stripe of width $\Delta d_i$ parallel to the critical curve at distance $d_i$ corresponding to a bin in the histogram of transient-image offsets with respect to the critical curve, $N_i(d_i)$. We subdivide each region in $M$ sub-stripes at regularly spaced distances $d_{ij}$ within the stripe/bin (i.e., in the range $d_i-\Delta d_i/2$ to $d_i+\Delta d_i/2$). If $\bar \mu_{ij}(d_{ij})$ are the macro-magnifications induced by the cluster at these distances, we calculate the PDF of the strip/bin as the average of the PDFs of a population of micro- or milli-lenses (stars or subhaloes) at macro magnifications $\bar \mu_{ij}$, $p^{\bar \mu_{ij}}_{m}(\mu)$, weighted by the probability of this macro magnification, $p_{\rm cl}(\bar \mu_{ij})$, 

\begin{equation}
\label{eq:M2}
p_i(\mu)\propto \sum_{j=1}^{M} p^{\bar \mu_{ij}}_{\rm m}(\mu)  p_{\rm cl}(\bar \mu_{ij}).
\end{equation} 
We typically take $M$ between 10 and 1000. Averaging in this way, we reduce the noise induced by the randomness of the micro- or milli-lenses locations (a nuisance variable), with the bonus of a better sampling of the macro-magnification within each bin. To calculate $\bar \mu_{ij}$, we take into account that at small distances from the critical curve (linear approximation, \citealp{1986ApJ...310..568B,1992grle.book.....S}) the convergence, $\kappa$, and shear,  $\gamma$,  depend only on the magnification, which, in turn, depends only on the distance\footnote{The validity of the approximation relies on the small distances involved (less than 1 arcsecond) as compared with the scale of the critical curve (several tens of arcseconds).}, $|\mu_{\pm}|\propto 1/|d|$. To estimate the macro magnifications,  $\bar \mu_{ij}(d_{ij})$, using this relationship, we take as reference the intersection of the critical curve with the Dragon Arc at the region labeled as B in Figure 1 from \cite{2025ApJ...978L...5B}, which is the most regular and also the most populated with transient images. {We discuss the impact of this assumption\footnote{As the gradients of the macro magnification at the different intersections between the critical curve and the lensed galaxy are different, it may be more adequate to take a distribution in macro-magnifications instead of a distribution in distances, however, we follow this way to compare with Broadhurst et al. 2025.} in the fit of the histogram of offsets in section \ref{sec:good}.} In Figure 1 from \cite{2025ApJ...978L...5B}, in region B the contours corresponding to $\mu\sim\pm 100$ are at distance $d\sim \pm0.35$ arcsecs from the critical curve. Thus, $|\mu_{\pm}|= 35''/|d|$. On the other hand, $\kappa-\gamma=1-2\gamma_c$, where $\gamma_c$ is the shear at the critical curve. If, for simplicity, we adopt $\gamma_c=0.5$, then  $\kappa=\gamma$. We take the central distances,  $d_i$, and the widths, $\Delta d_i$, of the bins  from Figure 3 of \cite{2025ApJ...978L...5B}. For the cluster PDF, $p_{\rm cl}(\bar\mu_{ij})$, we use the result of the  analytical SIS model,  $p(\mu)\propto (\mu-1)^{-3}$, which close to the critical curve coincides with the asymptotic limit for high magnifications, $p(\mu)\propto \mu^{-3}$ (fold caustic approximation, \citealp{1992grle.book.....S}).

Once the macro-magnifications induced by the cluster, $\bar\mu_{ij}$, are obtained, we calculate $p^{\bar\mu_{ij}}_{\rm m}(\mu)$ from magnification maps, using the IPM technique. To calculate the gravitational effect of the subhaloes we have used the TNG numerical density profiles. In Einstein radius units of the micro- or milli-lens, we compute magnification maps of size $4\times \sqrt{500/{\bar \mu}}$ and $3000\times 3000$ pixels. Then, we derive the PDFs of the M magnification maps, and obtain $p_i(\mu)$ from their weighted average (Eq. \ref{eq:M}) after normalization. We have not considered a mass spectrum for the stars because it has a very low impact on the PDFs taking into account that the size of the source is very much smaller than the Einstein radius of the stars. In the case of the subhaloes, the mass is not an issue in terms of resolution for the same reason but the detailed shape of the profiles, in particular their compactness plays an important role that we discuss in the next section.

\subsubsection{Mixed population of stars and subhaloes \label{sec:mixed}}

The size of the magnification maps of individual stars or subhaloes is defined in units of their Einstein radius, which scales as $\sqrt{M}$, so the pixel size is also defined relative to it. Since the tail of the magnification PDF is sensitive to the map resolution in these units, we consistently compute the PDFs of stars alone or subhaloes alone from maps with the same size and the same resolution in Einstein radii. However, when we consider a mix of stars and subhaloes, the ratio between scale factors, $\sqrt{M_{sh}/M_*}$,  may be of the order of $10^{4}$, and to preserve at once the spatial resolution in units of the Einstein radius of the stars and the size of the map in units of the Einstein radius of the subhaloes is unaffordable. To solve this problem we can distribute subhaloes and stars at the image plane as if we were going to compute a map scaled to $\sqrt{M_{sh}}$ but perform the inverse mapping of a region scaled to $\sqrt{M_*}$ to compute a map of the size and resolution matching the requirements for the stars. Given the very small number density of the subhaloes as compared with that of the stars, the effect of the subhaloes can be well represented by a external shear but it is going to be affected by very large random fluctuations. For this reason, we need to average many realizations (typically hundreds) to obtain a smooth PDF. In some way, this is like averaging the statistical properties of sub-maps randomly drawn from a virtual, single, very large magnification map.

Then, the first step to calculate the magnification map, after distributing randomly stars and subhaloes,  is to trace back, under the action of the cluster and the subhaloes, the four vertices and the center of the rectangular region which is the image of the magnification map (under the action of the cluster alone) to calculate the global lens transformation induced by the combined action of cluster and subhaloes characterized by $(\kappa_{ext},\gamma_{ext})$\footnote{In the case of the very compact subhaloes we directly use the analytical result for point masses to infer $\gamma_{ext}$ (we have  checked that the numerical and analytical procedures give the same results for point masses).}. Then, the magnification map is calculated for the stars considering this external field in the usual way. Finally, we extract the PDFs of the different map realizations and average them. In practice, the fluctuations within the mean magnifications of the different realizations may be very large, and to obtain high S/N PDFs we first calculate from 100000 realizations, the histogram of $\mu_{ext}$, $N(\mu_{ext})$, and weight with this histogram the average of individual PDFs spanning all the range of magnifications. Specifically, we normalize $N(\mu_{ext})$ setting the maximum $N_{max}(\mu_{ext})=10$, calculate $N(\mu_{ext})$ magnification maps for each value of $\mu_{ext}$ and average the resulting PDFs. This implies averaging a total of between 10 and 500 PDFs, depending on the distance from the critical curve.

\subsection{Impact of the spatial resolution} 

{In principle, the spatial sampling of our magnification maps should be comparable to the size of the AGB and RGB stellar discs, and this is true for the maps based on stars and, at a very high computational cost, also for the maps corresponding to mixed populations of stars and subhaloes. However, it does not make sense to try to achieve this resolution when only subhaloes are considered. Taking into account that to reproduce the observations, magnifications $\mu\gtrsim 1000$ are required, the goal is to match the asymptotic trend in the tail of the probability distribution of magnifications for fold caustics, $PDF(\mu)\propto \mu^{-3}$.
 
Tests carried out for low values of the fraction of mass in subhaloes $\alpha_{sh}=0.00125, \, 0.0025$, which approximate the sparse case, indicate that in Einstein radius units we match the resolution needed to faithfully account for the PDF at large magnifications, $\mu\gtrsim 1000-3000$.}

\FloatBarrier

% Referencias
\bibliographystyle{aasjournal}
\bibliography{references}

\end{document}